\documentclass[pdflatex,sn-mathphys-num]{sn-jnl}

\usepackage{graphicx}%
\usepackage{multirow}%
\usepackage{amsmath,amssymb,amsfonts}%
\usepackage{amsthm}%
\usepackage{mathrsfs}%
\usepackage[title]{appendix}%
\usepackage{xcolor}%
\usepackage{textcomp}%
\usepackage{manyfoot}%
\usepackage{booktabs}%
\usepackage{algorithm}%
\usepackage{algorithmicx}%
\usepackage{algpseudocode}%
\usepackage{tabulary}
\usepackage{lscape}
\usepackage{array}
\usepackage{longtable}
\usepackage{listings}%
\usepackage{tikz}
\usepackage{caption}
\usepackage{lineno}
\usetikzlibrary{shapes.geometric, arrows.meta, positioning}
\definecolor{mpatcolor}{RGB}{204, 85, 0} 

\tikzset{
    decision/.style={diamond, draw, fill=blue!20, text width=12em, 
                     text badly centered, inner sep=0pt, node distance=2cm},
    process/.style={rectangle, draw, fill=green!20, text width=12em, 
                    text centered, inner sep=5pt, node distance=1.5cm},
    process2/.style={rectangle, draw, fill=blue!20, text width=12em, 
                    text centered, inner sep=5pt},                
    terminal/.style={rectangle, draw, fill=red!20, text width=12em, 
                     text centered, inner sep=5pt},
    line/.style={draw, -{Stealth}},
    yes/.style={above, midway, font=\small},
    no/.style={right , midway, font=\small}
}

\theoremstyle{thmstyleone}%
\theoremstyle{thmstyletwo}%

\theoremstyle{thmstylethree}%

\begin{document}

\title[Article Title]{Union dissolution of migrant and inter-ethnic couples in Finland}


\author*[1]{\fnm{Chandreyee} \sur{Roy}}\email{chandreyee.roy@aalto.fi}
\author[1]{\fnm{Kunal} \sur{Bhattacharya}}
\author[1]{\fnm{Marco} \sur{Patriarca}}
\author[2]{\fnm{Robin} \sur{Dunbar}}
\author[3]{\fnm{Anna} \sur{Rotkirch}}
\author[1]{\fnm{Kimmo} \sur{Kaski}}

\affil*[1]{\orgdiv{Department of Computer Science}, \orgname{Aalto University School of Science}, \orgaddress{\city{Espoo}, \country{Finland}}}

\affil[2]{\orgdiv{Department of Experimental
Psychology}, \orgname{University of Oxford}, \orgaddress{\city{Oxford},\country{UK}}}

\affil[3]{\orgdiv{Population Research Insititute}, \orgname{Väestöliitto}, \orgaddress{\city{Helsinki}, \country{Finland}}}


\abstract{
Finland's diversity in ethnicity has been increasing over the last couple of decades and it is slowly evolving from quite a homogeneous society to a more multi-cultural and diverse one. Therefore, it is natural that more inter - cultural union formation will occur over time. Understanding the factors that influence partnership stability across different Regions of Origin (ROO) groups is crucial to understand the dynamics of inter-ethnic relationships in contemporary society. In this study, we utilize the Finnish register data to examine the risks of partnership dissolution among different ethnic groups and Inter-ROO couples with one Finnish partner. We analysed a longitudinal population level dataset of couples residing in Finland using Cox Proportional Hazards models and estimated two primary models: (1) one based solely on homophillic couples i.e. couples where both individuals belong to the same ROO and assess their effects on the dissolutions of relationship, and (2) a model examining the combined effect of ROO groups with Finnish partners. We also included the effects of male and female partner ROO in the second model. Socioeconomic factors, including income, education, occupation, and age at the beginning of the partnership, were added as covariates along with shared biological children and cohabitation without marriage among the couples. Our findings reveal significant heterogeneity in partnership stability across ROO groups. Disparities based on different ROOs in partnership stability are largely explained by socioeconomic factors, education and income in particular. We find that cohabitation substantially increases the dissolution risk across all groups while having children reduces the risk. Additionally, higher disposable incomes for females were associated with higher risks of separation in both models. Finally, we find that couples with a non-Finnish male partner have a higher risk of dissolution than couples with a non-Finnish female partner. 
}




\maketitle

\section{Introduction}\label{sec1}

Until recently, Finland has been ethnically and culturally 
a homogeneous society with the first major immigration occurring in the 1990s that included a significantly high percentage of foreign born individuals \cite{korkiasaari2003finnish}. Several global geopolitical changes and domestic factors have led to an increasing trend of foreign citizens migrating to the country, leading to a more diverse society, although 
the overall percentages are low. The leading causes of migration can be attributed to several reasons including economic activity \cite{hooghe2008migration}, globalisation \cite{melegh2004globalisation}, established migration networks\cite{gurak1992migration}, and family related migration \cite{pellander2016gatekeepers}, among others. Therefore, having a partner from abroad or of different ethnicity or speaking a different native language
are on a rising trend in Finland \cite{intercultural_marr}.
The path to forming a partnership can be through cohabitation or marriage with first occurrence of such an event being considered to be a pivotal change in a human's life course \cite{trigos2026age} that promotes 
childbearing \cite{baizan2004interrelations}. 

Marriage and cohabitation among couples has been extensively studied in the literature both from the perspectives of union formation\cite{baizan2004interrelations, jalovaara2012socio} and its dissolution\cite{berrington1999marital, lainiala2013intercultural}. Union formation is observed to have a positive association with the reduction of crime among men, marking it 
as a turning point in their lives \cite{airaksinen2023associations}. 
Moreover, in several studies, marriage has been associated with a lower risk of mortality 
\cite{joutsenniemi2006official,manzoli2007marital,leung2022association}. On the other hand, 
union formations at early age are 
associated with higher risks of dissolution \cite{berrington1999marital}. Although marriage has several benefits, including legal ones, it 
is widely promoted in the world in most cultures, but their rates have been decreasing in the past 
few decades \cite{herre2020marriages}. This is because couples 
have increasingly been 
opting to cohabit, which is seen as a precursor to marriage, but are often less willing to make the transition to more committed partnerships \cite{cantalini2024cohabitation, maenpaa2009cohabiting}. Furthermore, it has been observed that cohabitating couples are at a higher risk of separating than married couples \cite{zahl2023cohabitation, jalovaara2013socioeconomic}. It has also been observed that those who cohabit before marriage have less 
stability than 
those who marry without cohabitating \cite{liefbroer2006unmarried}. 
In Finland along with the other Nordic countries cohabitation
is associated with gender equality and high tolerance or social acceptance for non-traditional family behaviour. 
As a result the rates of cohabitations are high compared to rates of marriages, causing the rates of non-marital childbirths also to be quite high \cite{schwanitz2026changing}. 
Past research on family formation trends in Finland also show that first births among women have become delayed over the years and the probability of separation among couples is higher than before \cite{rahnu2023partnership}.  

In forming partnerships, homophily 
is known to play a prominent role, as individuals are likely choose partners based on age, religion, education, behavioural characteristics, among others \cite{kalmijn1998intermarriage}. 
Studies also show 
that individuals are more likely to choose partners based on similar educational backgrounds, religious beliefs, and even political choices. Marital satisfaction is also associated 
with similarity in key values and life goals with a lesser chance of conflict in 
relationships \cite{mcpherson2001birds}. 
However, there are several factors that can affect the dissolution status of cohabiting or married couples including 
the socio-economic positions of couples in  society \cite{jalovaara2001socio}, education, and relative position of partners in terms of income and unemployment \cite{maenpaa2009cohabiting}. These outcomes can also be affected by gender equality or other cultural reasons \cite{yodanis2005divorce}. 

Statistics Finland 
datasets provide yearly population-level descriptions of individuals, which give
researchers a unique perspective on understanding migration and the 
dynamics of couple formation and dissolution in Finland. These 
datasets allow researchers to overcome sampling biases and includes longitudinal information of the couple formation and dissolution along with and their socioeconomic statuses over the years on an individual level with the possibility of constructing a full timeline of their relationship status. We used the information from migration module to understand the region of origins (ROOs) of each of the individuals and the combinations of ROO pairs formed when a union occurs between two individuals. This allowed us to study all the inter-ROO couples that formed and ended within the study period of 1995-2019. 

The aim of this study is to understand how the formation of migrant and inter-ROO couple 
is prone to separate, using the rich Finnish register datasets. 
Past research has mostly included studying this from the Finnish perspective, i.e. couples with Finnish backgrounds.  In our study, we focus on investigating couples who are married to different ethnicities or have migrated to Finland. We investigate the dissolution of partnerships, both married and cohabitating partners, from the perspective of migrants residing in Finland using time-to-event analysis i.e. survival models. We divided the ROO pairs into two groups: homophilic groups in which the ROOs of the partners are the same and heterophilic groups in which the ROO of the partners are different (inter-ROO group). Furthermore, we modelled the union dissolution among different combinations of inter-ROO couples with at least one Finnish partner providing the perspective of sex differences among the unions.

We find that while homophillic marriages from the same ethnicities have a greater chance of survival than the inter-ethnic couples. Compared to Finnish couples, all other homophilic ethnicities had a lower risk of separating. Couples who have different ROO as partners are more at risk of separating than other groups. Cohabitation plays an important role in the dissolution of marriages and is different for different ROO groups. Consistent with past research, we find that children play an important role in partnership instability with couples having no children being at higher risks of separation for all ROOs. Socioeconomic factors also play a role in the instability of partnerships. 
In addition, we find that while individual partner origins from certain regions are less likely to separate, the combined couple effect reveals unique vulnerabilities in specific pairings.

\section{Results}\label{sec2}
\subsection{Descriptive results}

\begin{figure}[h]
    \centering
    \includegraphics[width=\textwidth]{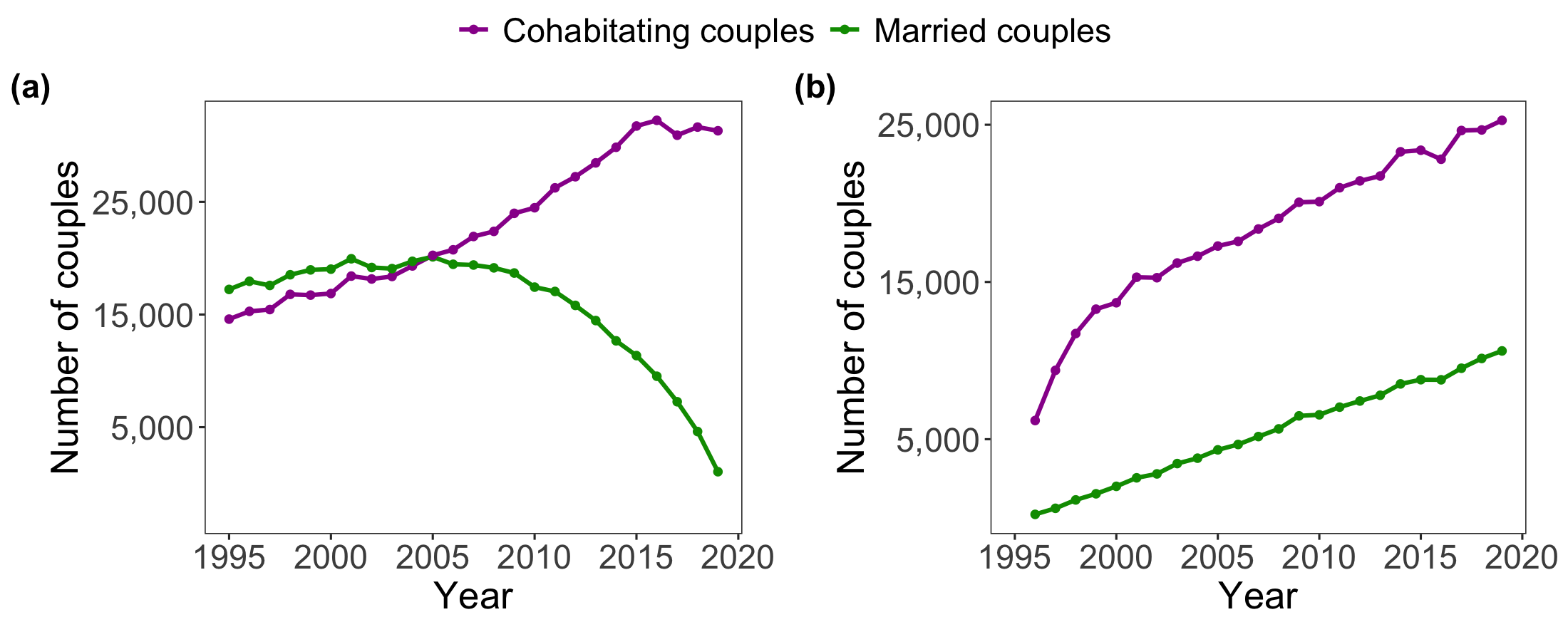}
    \caption{\textbf{The total number of couples that have formed and ended in each year between 1995 to 2019.} The two lines are plotted for married couples and only cohabitating couples that never married within the study period. We find that the number of cohabitating couples are increasing in number while the number of couples that marry are decreasing sharply in (a). In (b) we have plotted the total number of relationships that end with time and as expected we observe that breaking up of relationships happen in higher numbers among couples that only cohabit than couples that get married.  
    }
    \label{fig:master_data}
\end{figure}
\begin{figure}[h]
    \centering
    \includegraphics[width=\textwidth]{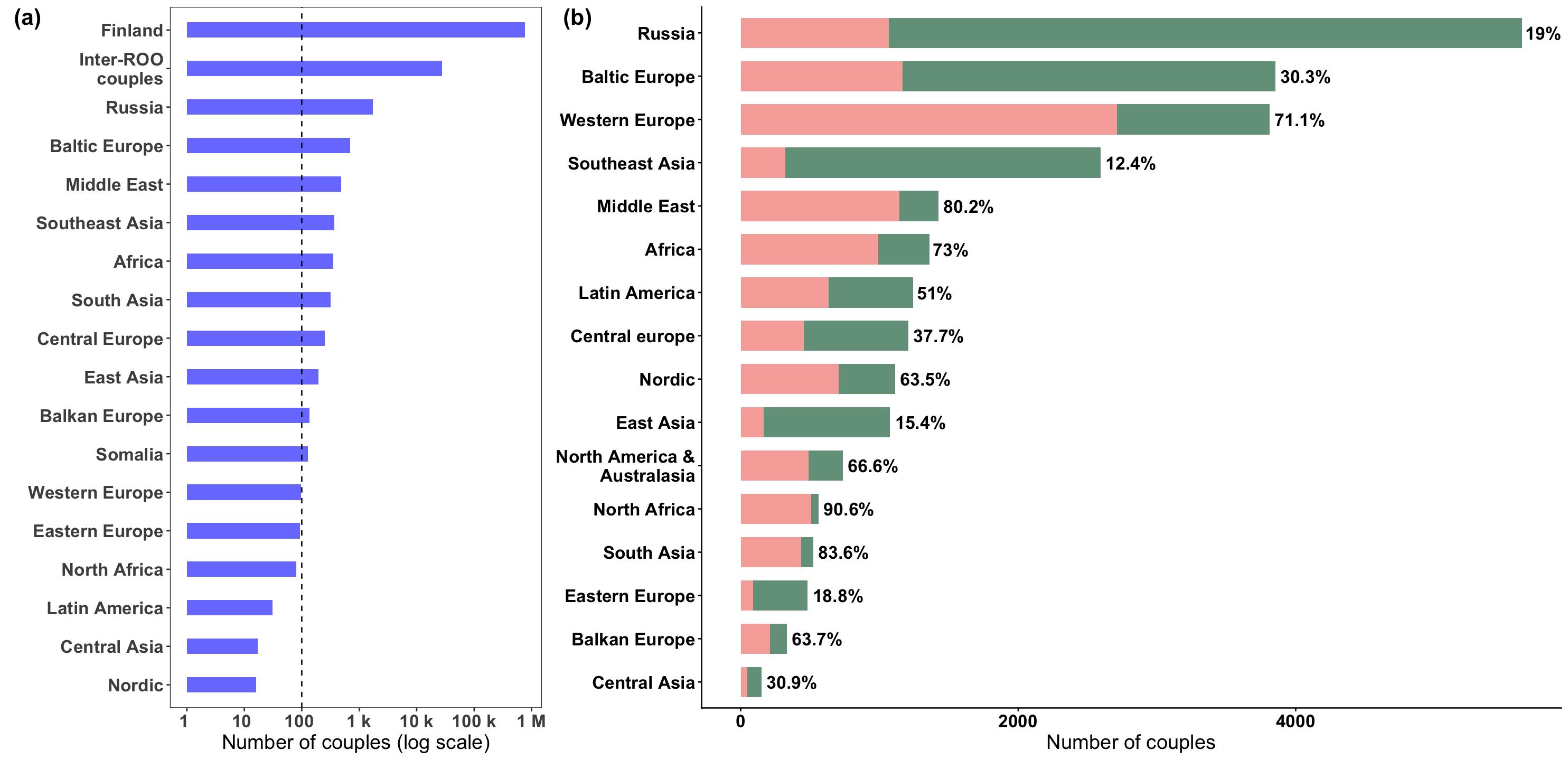}
    \caption{\textbf{Number of couples from different ROOs residing in Finland.} In (a) we plot the number of homophilic couples (i.e. couples having partners from the same ROO) along with the heterophilic (i.e. couples with partners from different ROOs referred to as ``Inter-ROO couples"). The number of all Finnish couples is, as expected, the highest followed by Inter-ROO couples. We have considered only those groups that have at least $\approx 100$ couples in the dataset (as indicated by the dotted lines). In (b) we have plotted the Inter-ROO couples that have at least one Finnish partner by the ROO of the non-Finnish partner. Here, each bar in the y-axis 
    is split by the sex composition of the couples with pink denoting couples in which the Finnish partner is a woman and the non-Finnish partner a man. On the other hand the green colour denotes couples in which the Finnish origin partner is a man and the non-Finnish partner a woman. The percentage at the end of each bar represents the share of the couples of the pink type. For example, the highest number of couples in the Inter-ROO group is the Finland-Russia group in which $19\%$ of the couples have a female Finnish origin partner with male partner being of Russian origin and the rest $81\%$ have male Finnish origin partner with female partner being of Russian origin. The group with highest percentage of couples with females of Finnish origin is observed in Finland-North Africa union with $90.6\%$ and the lowest in Finland-Southeast Asia group ($12.4\%$).} 
    
    \label{fig:couple_info}
\end{figure}
We first plot the total number relationships in the full dataset that were formed each year from 1995 to 2019 containing 
1,257,194 couples in Fig. \ref{fig:master_data}. As expected, the number of married couples have decreased while the number of couples that cohabit 
have increased. In Fig. \ref{fig:master_data}(b) we also plot the number of couples that are ending their relationship over time, where it is observed to rise for both groups with cohabitating couples ending their relationship in higher numbers than married couples. Next, we plot the number of couples in each ROO group of the 799,772 couples that resulted after combining all modules of the Finnish register data in Figure \ref{fig:couple_info}(a). The ROOs that are included in the survival models in later sections in Models 1-4 are Finland, Russia, Baltic Europe, Middle East, SouthEast Asia, Africa, South Asia, Central Europe, East Asia, Balkan Europe, Somalia and Western Europe with number of couples in each of these groups to be $\approx 100$ or higher. Therefore, the total number of couples reduced to 799, 533. We also included couples with each of the partners within a relationship belongs to different ROOs and termed them as Inter-ROO couples. In Figure \ref{fig:couple_info}(b) we plot the number of Inter-ROO couples that have at least 100 or more couples in each group with a total of 26,101 couples included for Models 5-8. The percentages of male or female Finnish partners in each of the groups within the Inter-ROO couples is plotted in Fig. \ref{fig:couple_info}(b) shown by the pink and green colours respectively. The inter-ROO group that had most female partners of Finnish origin was among the Finnish-North African couples and the least number was among the Finnish-Southeast Asian couples.

\subsection{Survival analysis on couples with partners belonging to same ROO}

In the present study, we examine the hazard rates using the Cox proportional hazards model, with our main focus on differences based on ROO groups who resided in Finland during the study period (1995 - 2019). In Model 1 we assess ROO alone with Finnish couples being the reference ROO. In Model 2 we added the effect of cohabitation and marriage and its interaction with ROO groups. Here, married Finnish couples were the reference group. In Model 3, we added the number of shared biological children as a time dependent variable between the couples with married Finnish couples having no children as the reference group. Finally, in Model 4 we add the effects of socioeconomic information of males and females together with their age at the beginning 
of the relationship or partnership as couples. The reference group for each of the socioeconomic variables in the models is provided in the Table \ref{tab:cox_table_coe}. The time dependent factors included yearly disposable income, occupation of the males and females in the relationship, and their residential area within the years that they were in a relationship. The time independent factors included age at the start of the relationship, the highest education of the male and the female at the time they were in the relationship. To access the potential selection bias that could arise from not including separation due to death of a partner, we conducted a sensitivity analysis by including only couples with both partners aged between 18-55 at the start of the partnership. We found no significant changes in the results of Table 1.

In the base Model 1 that contains only the ROOs of the couples, we observe that all ROOs have lower hazard ratios compared to Finnish ROO couples with p values $< 0.05$ except for Africa and Southeast Asia. South Asia has the smallest value (HR = 0.27, 95\% CI: 0.20-0.36) i.e. 73\% lower hazard of dissolution while Inter-ROO couples have the highest value (HR = 0.86, 95\% CI: 0.85-0.88) indicating that they have only 14\% lower hazard of relationship dissolution when compared to Finnish couples. On the addition of interacting effects of whether a couple is married or only cohabitating in Model 2, we observe that model is not able to fit an estimate of the hazard ratio 
for South Asia ROO and therefore was left out of the rest of the analysis. As expected, we observe that cohabitating Finnish couples have a significantly higher hazard ratio 
(HR = 6.6, 95\% CI: 6.61-6.72) when compared with their married counterparts. Interestingly, among  married couples, the Inter-ROO couples now have a 17\% higher hazard ratio 
(HR= 1.17, 95\% CI: 1.13-1.21) when compared to married Finnish couples. The hazard ratios 
of married Baltic Europe, Central Europe and East Asia increases when cohabitation is added in Model 2 but still with 30\%, 60\% and 49\% lower hazard rates than Finnish married couples. See Table \ref{tab:cox_table_coe} for detailed hazard ratio 
values in each of the ROOs. The interaction effects of cohabitation have been added in Table \ref{tab:model1to4_interaction}.    

With Model 3, we observe that among married couples with the same number of children, Inter-ROO couples have 14\% higher hazard rate of breaking up than married Finnish couples. Additionally, among Finnish couples with the same number of children, cohabitating couples have 6 times higher hazard rates of breaking up than married couples. Having children overall reduces the hazard ratios of breaking up for all ROOs (HR = 0.78, 95\% CI: 0.78-0.79). 

Finally, all the socioeconomic variables used for the fully adjusted Model 4 are mentioned in Table \ref{tab:cox_table_coe} with their respective reference groups. The Inter-ROO couples are still more likely to separate than Finnish couples while other groups are less likely to separate after adjusting for all socioeconomic factors used in the model. Couples from ROOs like Baltic Europe, Balkan Europe, Middle East, and Central Europe still have lower risk of dissolution compared to Finnish couples. The risk of dissolution among cohabitating couples remains high (approximately 5 times higher) when compared with married couples but reduced from the previous model after adjusting for socioeconomic variables. We also observe that higher income of the male partner was associated with low risk of dissolution (HR: 0.97, 95\% CI: 0.96-0.97) whereas higher female income was associated with higher risk of dissolution (HR: 1.25, 95\% CI: 1.24-1.25). A higher age of both male and female at the start of relation shows a slightly lower risk of separation. Additionally, we find that higher education is associated with lower risks of separation for both males and females and both partners living in the same areas (local or rural) had lower hazard ratios.

\begin{landscape}

\begin{longtable}{p{0.30\textwidth} p{0.0625\textwidth} p{0.15\textwidth} p{0.0625\textwidth} p{0.15\textwidth} p{0.0625\textwidth} p{0.15\textwidth} p{0.0625\textwidth} p{0.15\textwidth}}


\caption{\textbf{Coefficients of the Cox Proportional Hazards models for breaking up of partnerships. }The total number of couples and the number of events that occurred specific to each ROO group in each of the models are displayed in Table \ref{tab:event_info} in the SI. The $p$ values are added in the table as follows: $p<0.001$ (***), $p<0.01$ (**), $p<0.05$ (*). The Model 1 is the base model with only Region of Origin as the predictor, Model 2 includes the added effects of cohabitation among the different ROO groups (see Supplementary Table \ref{tab:model1to4_interaction} for the interaction coefficients), Model 3 includes the number of shared biological children between each of the couples, and finally, Model 4 is the fully adjusted model including the base model with Socio-economic factors as presented in the variable column. 
} \\
\toprule
\textbf{Variable} & \multicolumn{2}{c}{\textbf{Model 1}} & \multicolumn{2}{c}{\textbf{Model 2}} & \multicolumn{2}{c}{\textbf{Model 3}} & \multicolumn{2}{c}{\textbf{Model 4}} \\
& \multicolumn{2}{c}{(Base: ROO)} & \multicolumn{2}{c}{(+Cohabitation/Marriage)} & \multicolumn{2}{c}{(+ Children)} & \multicolumn{2}{c}{(+ Socioeconomic)} \\
\cmidrule(lr){2-3} \cmidrule(lr){4-5} \cmidrule(lr){6-7} \cmidrule(lr){8-9}
& \textbf{HR} & \textbf{95\% CI} & \textbf{HR} & \textbf{95\% CI} & \textbf{HR} & \textbf{95\% CI} & \textbf{HR} & \textbf{95\% CI} \\
\midrule
\endfirsthead
\multicolumn{9}{c}%
{{\bfseries \tablename\ \thetable{} -- continued from previous page}} \\
\toprule
\textbf{Variable} & \multicolumn{2}{c}{\textbf{Model 1}} & \multicolumn{2}{c}{\textbf{Model 2}} & \multicolumn{2}{c}{\textbf{Model 3}}  & \multicolumn{2}{c}{\textbf{Model 4}} \\
& \multicolumn{2}{c}{(Base: ROO)} & \multicolumn{2}{c}{( + Cohabitation/Marriage)} & \multicolumn{2}{c}{(+ Children)} & \multicolumn{2}{c}{(+ Socioeconomic)} \\
\cmidrule(lr){2-3} \cmidrule(lr){4-5} \cmidrule(lr){6-7} \cmidrule(lr){8-9}
& \textbf{HR} & \textbf{95\% CI} & \textbf{HR} & \textbf{95\% CI} & \textbf{HR} & \textbf{95\% CI} & \textbf{HR} & \textbf{95\% CI} \\
\midrule
\endhead
\bottomrule
\multicolumn{9}{r}{{Continued on next page...}} \\
\endfoot
\bottomrule
\endlastfoot
\multicolumn{9}{l}{\textbf{ROO}} \\
\multicolumn{9}{l}{Reference: Finnish couples} \\
\addlinespace
Inter-ROO couples & 0.86*** & (0.85, 0.88) & 1.17*** & (1.13,1.21)&  1.15***& (1.11, 1.19) &  1.25*** & (1.21, 1.30) \\
Baltic Europe & 0.58*** & (0.50, 0.67) & 0.70* & (0.52,0.92) & 0.73* & (0.55, 0.97) &  0.67** & (0.51, 0.89)\\
Southeast Asia & 0.94 & (0.78, 1.12) & 0.93 &(0.64, 1.33) & 0.97 & (0.68, 1.40) & 0.75 & (0.52, 1.07)\\
Russia & 0.57*** & (0.53, 0.63) & 0.93 & (0.82, 1.06) & 0.93 & (0.82, 1.05) &  0.93 & (0.81, 1.05) \\
Balkan Europe & 0.30*** & (0.20, 0.46) & 0.54*  & (0.32, 0.94) & 0.59 & (0.34, 1.02)&  0.47** & (0.27, 0.82) \\
South Asia & 0.27*** & (0.20, 0.36) & - &  - & - & - & -  & - \\
Somalia & 0.66* &  (0.48, 0.93)& 0.93 & (0.56, 1.55) & 1.25 & (0.76, 2.08) &  0.82 & (0.49, 1.36) \\
Middle East & 0.43*** & (0.36, 0.52) & 0.85 &  (0.67, 1.08)& 0.91& (0.72, 1.16) &  0.60*** & (0.47, 0.77) \\
Western Europe & 0.37*** & (0.22, 0.60) & 0.32* & (0.10, 0.98)& 0.31* & (0.10, 0.98) &  0.43 & (0.14, 1.34)\\
Africa & 0.89 & (0.75,1.07) & 0.78 & (0.54, 1.12) & 0.92 & (0.64, 1.32)&  0.89 & (0.62, 1.28) \\
Central Europe & 0.33*** & (0.24,0.44) & 0.40*** &  (0.22, 0.67)& 0.39*** & (0.22, 0.66)&  0.50* & (0.29, 0.86)\\
East Asia & 0.46*** &  (0.34, 0.63) & 0.51* & (0.29, 0.87) & 0.52* & (0.30, 0.89) & 0.63 &  (0.37, 1.08) \\
\addlinespace
\multicolumn{9}{l}{\textbf{Cohabitation/Marriage}} \\
Cohabitation & & & 6.67*** & (6.61, 6.72) & 6.11***& (6.06, 6.16) & 4.96*** & (4.91, 5.00) \\
\addlinespace
\multicolumn{9}{l}{\textbf{Children}} \\
Number of biological children  & & &  &  & 0.78***& (0.78, 0.79)& 0.77*** & (0.76, 0.77)\\
\addlinespace
\multicolumn{9}{l}{\textbf{Socioeconomic Resources}} \\
\multicolumn{9}{l}{\quad \textit{Income}} \\
Male & & & & & & & 0.97*** &(0.96, 0.97) \\
Female & & & & & & & 1.25*** & (1.24, 1.25)\\
\addlinespace
\multicolumn{9}{l}{\quad \textit{Age at the start of partnership}} \\
Male & & &  & & & & 0.99*** & (0.99, 0.99) \\
Female & & & & & & & 0.97*** & (0.97, 0.97) \\
\addlinespace
\multicolumn{9}{l}{\quad \textit{Occupation (Male)}} \\
\multicolumn{9}{l}{Reference level: Lower level employees} \\
Manual workers & & & & & & & 0.81*** & (0.80, 0.82) \\
Others (conscripts) & & & & & & & 0.91*** & (0.87, 0.95)\\
Pensioners & & & & & & & 1.00 & (0.98, 1.03)\\
Self-employed & & & & & & & 0.95*** & (0.93, 0.96)\\
Senior officials & & &  & & & & 1.13*** & (1.12, 1.15) \\
Student & & &  & & & & 1.12*** & (1.10, 1.14)\\
Unemployed & & & & & & & 1.07*** & (1.06, 1.09) \\
\addlinespace
\multicolumn{9}{l}{\quad \textit{Occupation (Female)}} \\
\multicolumn{9}{l}{Reference level: Lower level employees} \\
Manual workers & &  & & & & & 0.97*** & (0.96, 0.98) \\
Others (conscripts) & & & & & & & 1.46*** & (1.24, 1.73)\\
Pensioners & & & & & & & 1.22*** & (1.19, 1.25)\\
Self-employed & &  & & & & & 1.01 & (0.99, 1.03) \\
Senior officials & & & & & & & 1.21*** & (1.19, 1.22)\\
Student & & & & & & & 1.23*** & (1.22, 1.25)\\
Unemployed & & & & & & & 1.22*** & (1.20, 1.23)\\
\addlinespace
\multicolumn{9}{l}{\quad \textit{Education (Male)}} \\
\multicolumn{9}{l}{Reference level: Doctor's} \\
Master's & & & & & & & 1.10*** & (1.06, 1.15)\\
Bachelor's & & & &  & & & 1.14*** & (1.09, 1.19)\\
Short cycle tertiary & &  & & & & & 1.44*** & (1.38, 1.51)\\
Post secondary non-tertiary & & & & & & & 0.97 & (0.91, 1.02)\\
Upper secondary & & & & & & & 1.77*** & (1.69, 1.85)\\
\addlinespace
\multicolumn{9}{l}{\quad \textit{Education (Female)}} \\
\multicolumn{9}{l}{Reference level: Doctor's} \\
Master's & & & & & & & 1.51*** & (1.43, 1.58) \\
Bachelor's & & & & & & & 2.02***& (1.92, 2.12)\\
Short cycle tertiary & & & & & & & 2.58*** & (2.46, 2.72)\\
Post secondary non-tertiary & & & & & & & 1.75*** & (1.64, 1.86)\\
Upper secondary & & & & & & & 3.39*** & (3.22, 3.56) \\
\addlinespace
\multicolumn{9}{l}{\quad \textit{Residential status}} \\
\multicolumn{9}{l}{Reference level: Mixed} \\
Both Urban & & & & & & & 0.04*** & (0.04, 0.04) \\
Both Rural & & & & & & & 0.07*** & (0.07, 0.07)\\
\addlinespace

\label{tab:cox_table_coe}
\end{longtable}

\end{landscape}

\subsection{Survival analysis of couples with partners belonging to different ROOs}

We carried out a survival analysis for 
the Inter-ROO couple groups with at least one partner having Finnish ROO. The reference group for the ROO of the non-Finnish partner was chosen to be Russian in Models 5 - 8. This was chosen as the reference since they were the largest in number in the dataset (see Fig. \ref{fig:couple_info}). In Model 5 when the only covariate is the ROO of the partner, then we find that Africa, Baltic Europe, Middle East, North Africa, and South Asia have higher hazard ratios 
than the reference group while Central Europe, Latin America, Nordic, North America \& Australasia, South East Asia and Western Europe have lower risks. Balkan Europe, Central Asia, and Eastern Europe are statistically indistinguishable from Russia. 

The effect of gender in dissolution risks of partnerships in Model 6 are quite strong as can be observed in the Table \ref{tab:cox_table_inter_ethnic}, with the hazard ratio 
being stronger for male non Finnish partners (HR: 1.78, 95\% CI: 1.70-1.87). After controlling for gender, ROOs like Africa, Middle East, North Africa and South Asia no longer have significant risks of separation, indicating that the non-Finnish partner's gender explains much of the ethnic differences in Model 6. The low risk ROOs like Central Europe, Latin America, Nordic, North America \& Australasia, and Western Europe get even lower in Model 6. 

Cohabitating couples are predictably observed to have higher hazard ratio (HR: 6.40, 95\% CI: 5.86-6.98) while each additional children lowers the risk (HR: 0.73, 95\% CI: 0.70-0.75) as seen in the coefficients from Model 7. Some risks that were explained through the gender of the non-Finnish partner are now significant after adjusting for fertility and the type of union (cohabitating or married couples) in model 7.

After adjusting for socioeconomic variables in the fully adjusted Model 8, we find that Central Europe and Middle east lose significance of the hazard ratios indicating that the residual gap was explained by the social backgrounds. On the other hand, the risk of dissolution remains significantly higher than Russia for ROOs like Africa, North Africa, and South Asia. Partners with ROO having lower risks of separation are from Nordic, Western Europe, Southeast Asia, East Asia, Balkan Europe, Baltic Europe and North America \& Australasia. The hazard ratios of cohabitation and number of children are still consistent with the previous models in which cohabitation is associated with higher risk of dissolution (HR: 4.53, 95\% CI: 4.12-4.97) while the number of children in a family reduces the risk (HR: 0.72, 95\% CI: 0.70-0.75). 

Among the socioeconomic variables we find similar results as seen in Models 1-4. A higher income for males relative to the female income lower risk of separation (HR: 0.93, 95\% CI: 0.90, 0.95). Or equivalently higher female income share is associated with higher risks of separation (HR: 1.27, 95\% CI: 1.24, 1.30). Starting a relationship at later ages are also associated with slightly more stability with small but significant effects.

Unemployment is associated with high dissolution risks for both male (HR: 1.24, 95\% CI: 1.15, 1.34) and female (HR: 1.34, 95\% CI: 1.25, 1.44) genders. The high hazard value observed for "Others (conscripts)" for women (HR: 3.70, 95\% CI: 1.18, 11.54) reflects a small number of individuals rather than  a causal effect due to the large confidence intervals. Male manual workers have slightly lower risk when compared with a low level employee whereas female manual wrokers had higher risks. Additionaly, female ``Pensioners" were also associated with higher risk of separation in all the ROOs (HR: 1.57, 95\% CI: 1.32, 1.88). Again, we observe that higher education in case of both males and females imply 
a lower risk of dissolution, with females having more prominent risks ($\approx 2$ times more for Upper secondary and Bachelors). Living in the same area be it urban or rural is less risky than when either one of the partner living in different locations.

\begin{landscape}
    
\begin{longtable}{p{3.5cm} l l l l l l l l}
\caption{\textbf{Coefficients of the Cox Proportional Hazards models for Inter-ROO couples with a Finnish partner. }The p values are added in the table as follows: $p<0.001$ (***), $p<0.01$ (**), $p<0.05$ (*). The Model 5 has only ROO group as the predictor and Model 6 includes the gender along with ROO of the non-Finnish partner among the couples in the Inter-ROO unions. Model 7 adds the cohabitation and number of children as predictors and finally the full model with socioeconomic variables are added in the Model 8. 
}
\\
\toprule
\textbf{Variable} & \multicolumn{2}{c}{\textbf{Model 5}} & \multicolumn{2}{c}{\textbf{Model 6}} & \multicolumn{2}{c}{\textbf{Model 7}}  & \multicolumn{2}{c}{\textbf{Model 8}}  \\
& \multicolumn{2}{c}{(BASE: ROO of partner)} & \multicolumn{2}{c}{(+ gender of partner)} & \multicolumn{2}{c}{(+ cohabitation + children )} & \multicolumn{2}{c}{( + socioeconomic)}  \\
\cmidrule(lr){2-3} \cmidrule(lr){4-5} \cmidrule(lr){6-7} \cmidrule(lr){8-9} 
& \textbf{HR} & \textbf{95\% CI} & \textbf{HR} & \textbf{95\% CI} & \textbf{HR} & \textbf{95\% CI} & \textbf{HR} & \textbf{95\% CI} \\
\midrule
\endfirsthead
\multicolumn{9}{c}%
{{\bfseries \tablename\ \thetable{} -- continued from previous page}} \\
\toprule
\textbf{Variable} & \multicolumn{2}{c}{\textbf{Model 5}} & \multicolumn{2}{c}{\textbf{Model 6}} & \multicolumn{2}{c}{\textbf{Model 7}}  & \multicolumn{2}{c}{\textbf{Model 8}}  \\
& \multicolumn{2}{c}{(BASE: ROO of partner)} & \multicolumn{2}{c}{(+ gender of partner)} & \multicolumn{2}{c}{(+ cohabitation + children )} & \multicolumn{2}{c}{( + socioeconomic)}  \\
\cmidrule(lr){2-3} \cmidrule(lr){4-5} \cmidrule(lr){6-7} \cmidrule(lr){8-9} 
& \textbf{HR} & \textbf{95\% CI} & \textbf{HR} & \textbf{95\% CI} & \textbf{HR} & \textbf{95\% CI}  & \textbf{HR} & \textbf{95\% CI}  \\
\midrule
\endhead
\bottomrule
\multicolumn{9}{r}{{Continued on next page...}} \\
\endfoot
\bottomrule
\endlastfoot
\multicolumn{9}{l}{Reference ROO group: Russia} \\
\addlinespace
Africa & 1.35*** &  (1.23, 1.47) & 0.95 & (0.87, 1.04) & 1.65*** & (1.44, 1.90) & 1.47***  & (1.27, 1.69)  \\
Balkan Europe & 0.96 & (0.80, 1.16) & 0.71*** &  (0.59, 0.86)& 0.77 & (0.55, 1.07)& 0.69*   & (0.49, 0.95)  \\
Baltic Europe & 1.16*** & (1.09, 1.23) &  1.07* &  (1.00, 1.14) & 0.89 & (0.79, 1.01) & 0.79***  & (0.70, 0.89)  \\
Central Asia & 1.18 &  (0.92, 1.53) & 1.10 & (0.86, 1.42)& 0.59 & (0.32,1.06) & 0.57   &  (0.32, 1.04) \\
Central Europe & 0.84** & (0.75, 0.93) & 0.72***  & (0.65, 0.81) & 0.83* & (0.69, 0.99) & 0.86  & (0.72, 1.03)  \\
East Asia & 0.58*** & (0.51, 0.66) & 0.58*** & (0.51, 0.66) & 0.64*** & (0.52, 0.77) & 0.67***  & (0.55, 0.81)  \\
Eastern Europe & 0.92 & (0.78, 1.08) & 0.91 & (0.78, 1.07) & 1.01 & (0.78, 1.30) & 1.01  & (0.79, 1.31)  \\
Latin America & 0.80*** &  (0.72, 0.88)& 0.64*** & (0.58, 0.71)  & 0.99 &  (0.85, 1.15) & 0.93  & (0.80, 1.09)  \\
Middle East & 1.50*** & (1.38, 1.64) & 1.02 & (0.93, 1.11) & 1.26** & (1.08, 1.48) & 1.02  &  (0.87, 1.19) \\
Nordic & 0.53*** & (0.47, 0.60) & 0.38*** &  (0.34, 0.44) & 0.42*** & (0.34, 0.53) &  0.44***  &  (0.35, 0.55)  \\
North Africa & 1.39*** &  (1.23, 1.57) & 0.91 & (0.80, 1.03) & 1.78*** & (1.51, 2.10) & 1.45***  &  (1.23, 1.72)  \\
North America \& Australasia & 0.67*** & (0.59, 0.78) & 0.49*** & (0.42, 0.57)& 0.69*** & (0.56, 0.85) & 0.72**   & (0.58, 0.89)  \\
South Asia & 1.40*** &  (1.22, 1.60) & 0.95 & (0.83, 1.09) & 1.38** & (1.11, 1.71) & 1.30*  &  (1.05, 1.62) \\
 Southeast Asia & 0.61*** & (0.56, 0.66) & 0.62***  & (0.57, 0.68) &0.69*** & (0.61, 0.79)& 0.59***  & (0.52, 0.68)  \\
  Western Europe & 0.63*** & (0.58, 0.67) & 0.44*** & (0.41, 0.48) & 0.44*** & (0.38, 0.50)& 0.47***  &  (0.41, 0.55) \\

   
 \addlinespace
 \multicolumn{9}{l}{\textbf{Gender of partner}} \\
  Male partner &  &  & 1.78*** & (1.70, 1.87) & 1.38*** & (1.31, 1.44) &1.16*** & (1.11, 1.22)\\

\addlinespace

\multicolumn{9}{l}{\textbf{Children}} \\
Number of biological children  &    &     &     &   &0.73*** & (0.70, 0.75)  &   0.72***  & (0.70, 0.75) \\
\addlinespace
\multicolumn{9}{l}{\textbf{Cohabitation/Marriage}} \\
Cohabitation &    &     &     &     & 6.40***  & (5.86, 6.98)& 4.53***  &    (4.12, 4.97)\\
\addlinespace
\multicolumn{9}{l}{\textbf{Socioeconomic Resources}} \\
\multicolumn{9}{l}{\quad \textit{Income}} \\
Male &    &     &     &     & & &  0.93***  & (0.90 , 0.95) \\
Female &    &     &     &     & & &  1.27***  & (1.24, 1.30)\\
\addlinespace
\multicolumn{9}{l}{\quad \textit{Age at the start of partnership}} \\
Male &    &     &     &     &  & & 0.995*    & (0.99, 1.00) \\
Female &    &     &     &     &  & &  0.98***  & (0.98, 1.00) \\
\addlinespace
\multicolumn{9}{l}{\quad \textit{Occupation (Male)}} \\
\multicolumn{9}{l}{Reference level: Lower level employees} \\
Manual workers &    &     &     &     & & & 0.93*   &  (0.87, 0.99)  \\
Others (conscripts) &    &     &     &     &  & & 0.89   &  (0.63, 1.27) \\
Pensioners &    &     &     &     &  & & 1.11   &  (0.97, 1.28) \\
Self-employed &    &     &     &     &  & & 0.96   & (0.88, 1.05) \\
Senior officials &    &     &     &     &  & & 1.03   & (0.96, 1.11) \\
Student &    &     &     &     & & &  1.08   & (0.99, 1.18) \\
Unemployed &    &     &     &     &  & & 1.24***  &  (1.15, 1.34)\\
\addlinespace
\multicolumn{9}{l}{\quad \textit{Occupation (Female)}} \\
\multicolumn{9}{l}{Reference level: Lower level employees} \\
Manual workers &    &     &     &     & & &  1.07*  & (1.00, 1.13) \\
Others (conscripts) &    &     &     &     &  & & 3.70*  &   (1.18, 11.54)\\
Pensioners &    &     &     &     &  & & 1.57***   & (1.32, 1.88) \\
Self-employed &    &     &     &     & & & 1.08    & (0.98, 1.20) \\
Senior officials &    &     &     &     & & & 1.06    & (0.98, 1.13)\\
Student &    &     &     &     & & &  1.26***   & (1.18, 1.36) \\
Unemployed &    &     &     &     &  & &  1.34***  & (1.25, 1.44)\\
\addlinespace
\multicolumn{9}{l}{\quad \textit{Education (Male)}} \\
\multicolumn{9}{l}{Reference level: Doctor's} \\
Master's &    &     &     &     & & & 1.18    & (0.99, 1.41) \\
Bachelor's &    &     &     &     &  & &  1.25*  & (1.05, 1.50) \\
Short cycle tertiary &    &     &     &     & & & 1.34**    & (1.10, 1.62)\\
Post secondary non-tertiary &    &     &     &     &  & & 1.02   & (0.77, 1.34)\\
Upper secondary &    &     &     &     & & & 1.66***    & (1.39, 1.99) \\
\addlinespace
\multicolumn{9}{l}{\quad \textit{Education (Female)}} \\
\multicolumn{9}{l}{Reference level: Doctor's} \\
Master's &    &     &     &     & & & 1.41***     & (1.15, 1.72) \\
Bachelor's &    &     &     &     &  & & 1.65***   & (1.35, 2.03) \\
Short cycle tertiary &    &     &     &   &  & &  2.34***    &  (1.88, 2.91)\\
Post secondary non-tertiary &    &     &    &     &  & & 1.18    & (0.83, 1.67)\\
Upper secondary &    &     &     &     & & & 2.47***   & (2.01, 3.04) \\
\addlinespace
\multicolumn{9}{l}{\quad \textit{Residential status}} \\
\multicolumn{9}{l}{Reference level: Mixed} \\
Both Urban &    &     &     &     &  & & 0.07***   & (0.07, 0.08) \\
Both Rural &    &     &     &     & & &  0.04***   & (0.03, 0.04) \\
\addlinespace

\label{tab:cox_table_inter_ethnic}
\end{longtable}

\end{landscape}

\section{Methods}\label{sec11}

\subsection{Data and preprocessing steps}
The data was acquired from the Finnish register data compiled by Statistics Finland, which included the entire population of Finland from 1987 to 2020. We combined modules that contained longitudinal data related to basic demographic information of each individual, cohabitation details that included married and unmarried couples, child-parent information along with migration and location of the individuals. 

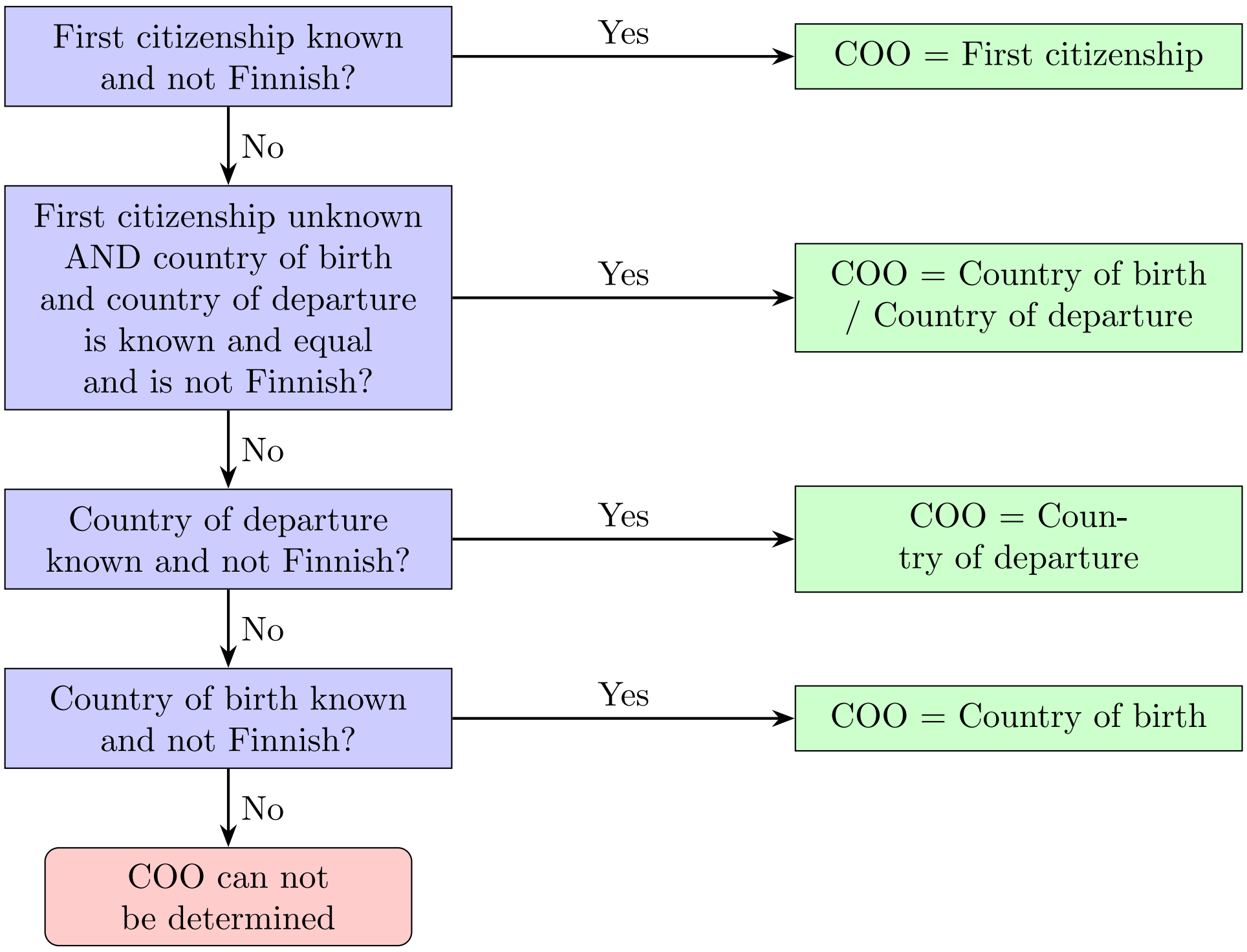
\begin{figure}[h]
    \centering
    \begin{tikzpicture}[
    node distance=0.8cm,
    decision/.style={diamond, draw, fill=blue!20, text width=5em, text badly centered, inner sep=-0.5pt, minimum width=1cm,font=\small},
    end/.style={rectangle, rounded corners, draw, fill=red!20, text width=10em, text centered, minimum height=1cm},
    arrow/.style={-Stealth, thick},
]


\node[process2] (d1) {First citizenship known and not Finnish?};

\node[process, right=of d1, xshift=2cm] (p1) {COO = First citizenship};

\node[process2, below=of d1] (d2) {First citizenship unknown AND country of birth and country of departure is known and equal and is not Finnish?};

\node[process, right=of d2, xshift=2cm] (p2) {COO = Country of birth / Country of departure};

\node[process2, below=of d2] (d3) {Country of departure known and not Finnish?};

\node[process, right=of d3, xshift=2cm] (p3) {COO = Country of departure};

\node[process2, below =of d3, ] (d4) {Country of birth known and not Finnish?};

\node[process, right=of d4, xshift=2cm] (p4) {COO = Country of birth};

\node[end, below=of d4] (end) {COO  can not be determined};

\draw[arrow] (d1) -- node[above, pos= 0.5] {Yes} (p1);
\draw[arrow] (d1) -- node[right, pos=0.5] {No} (d2);
\draw[arrow] (d2) -- node[above, pos= 0.5] {Yes} (p2);
\draw[arrow] (d2) -- node[right, pos=0.5] {No} (d3);
\draw[arrow] (d3) -- node[above, pos= 0.5] {Yes} (p3);
\draw[arrow] (d3) -- node[right, pos=0.5] {No} (d4);
\draw[arrow] (d4) -- node[above, pos= 0.5] {Yes} (p4);
\draw[arrow] (d4) -- node[right, pos=0.5] {No} (end);

\end{tikzpicture}

    \caption{The method of determining COO from the migration module in the Finnish register.}
    \label{fig:COE_algo}
\end{figure}

The migration data module contains the migration information of individuals from 1987 to 2020 and was used to find the Country of Origin (COO) of the individuals. The whole population was divided into individuals with Finnish 
and those with a foreign background. The COOs of individuals with a foreign background included in the present study were determined using their respective migration information from Statistics Finland. The metadata for migration include the year of migration, type of migration (immigration or emigration), country of departure/arrival, first and second citizenship along with their country of birth. We 
retrieved the data of 420,078 individuals with foreign background (including those born abroad and in Finland) up to the year 2020 whose migration information is known. For individuals born in Finland with foreign background, COO was assigned according to 
citizenship at the time of migration giving preference to the first citizenship. For this group of individuals with multiple migrations have been removed from the study since they include multiple countries and the COO cannot be determined in such a case. For individuals born in Finland we considered the first and the second citizenship to determine the COO and for individuals born abroad, we considered a combination of the country from which they first immigrated into Finland, country of birth, first and second citizenship depending on the availability of each of the variables in the register. 
The COO was assigned using the preferential order shown in Fig. \ref{fig:COE_algo}.

Next, the COO value is mapped to aggregated regions of 
the world depending on the similarity of location and/or culture and 
will henceforth be referred as Region of Origin (ROO) in the study. These groupings are adapted from \cite{bhattacharya2024urban} and are shown in Table \ref{tab:groupings}. The normalised fraction of individuals residing in Finland is shown in Fig. \ref{fig:COE_map} of the SI. 

After determining the ROO for each individuals, we created the partnership data that includes cohabiting couples as well as married couples from the cohabitation module in the Finnish register. In this 
module, each couple has anonymised IDs that match with the IDs in 
other modules, and we used the following variables to determine the start and end year of the relationships. The technical start date is the date when the couple first moved in together, whereas the technical end date is when they end the relationship due to separation or death. The register also has 
date of moving in and a date of separation in the dataset. If the couples married, then the dataset contains the date of marriage and the date of divorce if the relationship ended. We considered the start date of a relationship as the earliest date from the technical start date, date of moving in, and date of marriage, if any existed. For the end date of the relationship, we considered the earliest date from spouse death, separation, legal separation, divorce date, and the technical end date, if any existed. Any couple whose relationship ended due to either partner dying has been removed from the analysis and we included only heterosexual couples in the partnership data. A relationship is considered to have ended or split up when an end date exists in the register within the study period. Around 177,467 couples were found to have broken their relationships and then gotten back again, and some had these cycle of events repeated multiple times. We removed these couples from the dataset as we are not interested in studying these kinds of relationships and considered only 
couples who had cohabited or married (including those who cohabited first and then married). In addition, 
we studied partnerships that started within the years 1995 to 2019 (i.e. for about 24 years) that is set as the study period for the analysis. If a partnership started on the last day of the study period or if it started before 1995, then these have been removed from this analysis. After these preprocessing steps, we were left with 1,257,194 couples, 
of which 90\% were Finnish couples and 58\% were cohabiting couples, and around 47\% split from the partnership.

In our analysis we 
also included the child-parent module in the Finnish register data which 
contained the ID of the child and the IDs of the biological mother and father. We extracted the IDs of the child associated with the mother and father IDs from the partnership dataset. We found 358,203 couples had shared biological children within the study period. To model the relationships, we used survival analysis (see the Model Section for a more detailed description) and used 
the basic module from the Finnish register dataset. We combined this dataset with the partnership and the derived ROO dataset for our analysis. We chose time-independent variables to be the age of the partners at the start of the relationship and the highest educational degree of the individuals during the relationship period. 

The time-dependent variables were considered to be their yearly socioeconomic status, yearly disposable income, and residential status along with the number of shared children. The yearly socioeconomic status is classified according to an 
individual's main ocupation type, being i.e. 
self-employed, lower level employees, senior officials, manual workers, students, pensioners, unemployed, or Others (conscripts). We have included examples of the occupation types in Table \ref{tab:workers} in the SI.  If there were couples with either one or both partners' socio-economic status not available then they have been removed from the analysis. The education levels provided are Doctor's, Master's, Bachelor's, Short cycle tertiary, Post secondary non-tertiary, and Upper secondary. The residential status can be either urban or rural. If the individuals of the partnership lived in different residential area at the same year then we considered the residential status to be mixed. To reduce the loss of data in the form of missing data, we first looked at the percentage of available income information for each individual within the relationship period, then we retained only those individuals who had at least 90\% of their income data available in the register. The rest of the unknown income information was linearly interpolated from the rest of the income data. 
For unknown socioeconomic status, we considered the last status provided in the register data (in the relationship period) until their status changed to a new one or their partnership ended. If their status was unknown at the start of the relationship period, then we considered the status from the first time the data occurred in the table as the socioeconomic status of the individual. We followed the same procedure also 
for residential area. 
Finally, a derived variable called the number of shared biological 
children between couples was added as a time dependent variable in the data.

\begin{figure}[h]
    \centering
    \includegraphics[width=0.9\textwidth,height=4in]{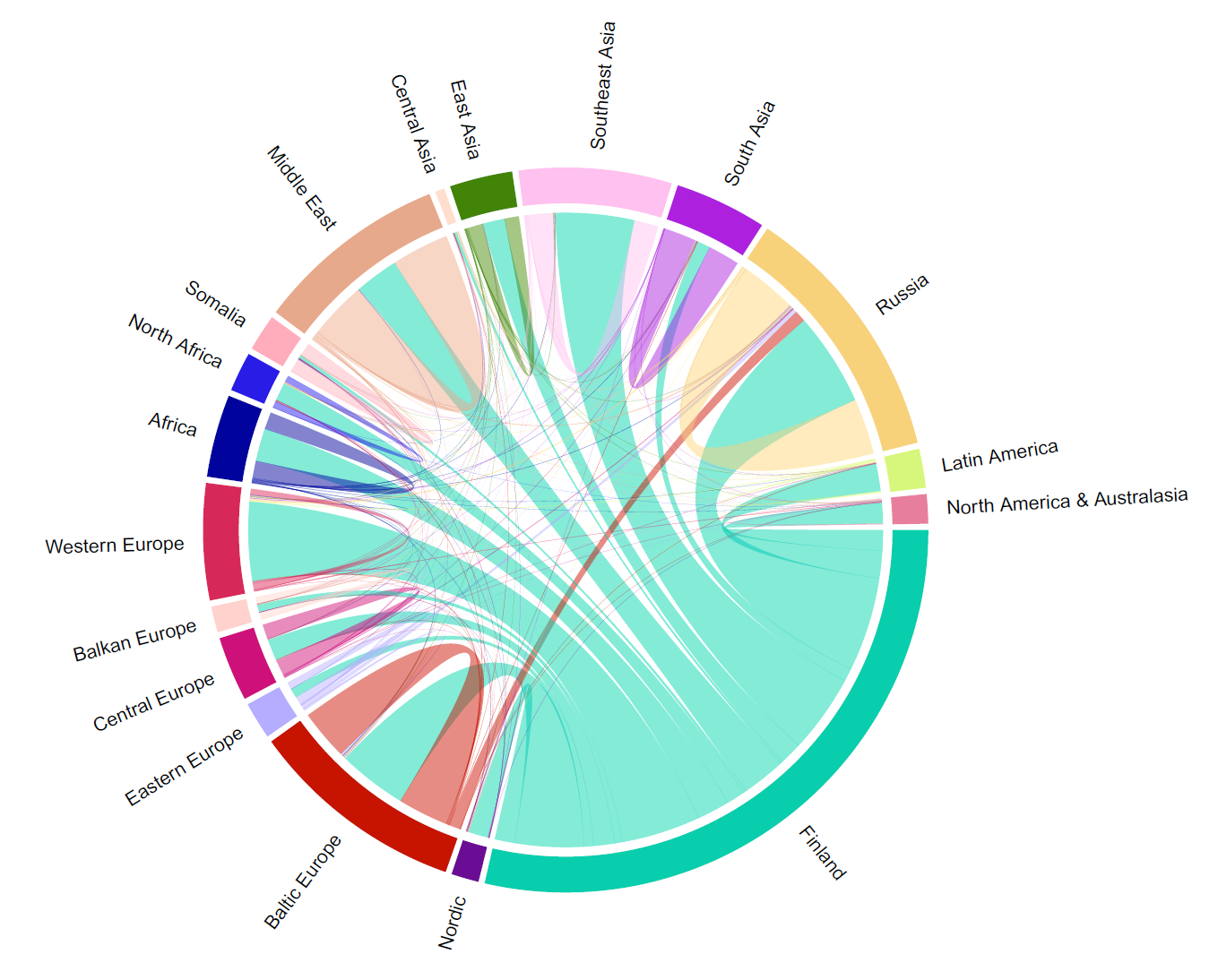}
    \caption{\textbf{Chord diagram representing all the 128,101 partnerships that occurred in Finland within the year 1995-2019.} The image highlights all combinations of ROO among the couples, excluding the Finnish-Finnish couples. Each colour represents an ROO from Table \ref{tab:groupings} and a coloured chord drawn between two ROOs represents partnerships between couples from those ROOs. The width of each chord is proportional to the number of couples belonging to the respective combination of ROOs connected by the chord. The ones that have greater than $\approx 100$ number of couples in the couple combinations are shown in Fig. \ref{fig:couple_info} (b) .
    }
    \label{fig:union}
\end{figure}

  After processing the fully combined dataset for the survival analysis to include time-dependent and independent information of both partners, we were left with 799,772 couples whose pairings are shown in a chord diagram in Figure \ref{fig:union}. In this study we focus on the differences of partnerships belonging to different regions or Region of Origin (ROO) residing in the Finland.

\subsection{Model}
\label{sec:model}

In order to model the relationships of the couples as a function of time, we used the Cox proportional hazard model \cite{cox1972regression, saarela2023divorce}. 
This 
is used to estimate the relative risk or hazard rate of the event of   
a relationship ending, 
as follows:
\begin{equation}
    \lambda (t|X) = \lambda_0(t) \exp(\beta_1 X_1 + \beta_2 X_2 + ... + \beta_N X_N)
    \end{equation}
where $\lambda(t)$ is the hazard function at time $t$, $\lambda_0(t)$ is the baseline hazard function when all predictors are 0 at time $t$ and $X_i$ represent the predictor variables with $i \in \{ 1,2...,N\}$ for N predictors. Each regression coefficient $\beta_i$ represents the log hazard ratio associated with a one unit change in the corresponding covariate $X_i$ with the other covariates constant. Therefore, the hazard ratio $HR = e^{\beta}$, is used to compare the hazard of a given category with that of a reference category. $HR > 1$ indicates a higher hazard of the event relative to the reference whereas $HR < 1$ indicates a lower hazard. $HR = 1$ indicates no difference in hazard. In the present study, we consider two different use cases of this model. First, we consider the couples belonging to same ethnicities and second, we consider them being of 
different ethnicities with at least one Finnish partner. For the first case, we choose Finnish couples as the reference group and in the second case we choose the non-Finnish partner's ROO being Russian as the reference group. 
In both cases the base models Model 1 and Model 5 assesses the unadjusted differences in the dissolution of the relationships between ROOs of the couples and the non-Finnish partner,  respectively. Model 2 was adjusted for the type of relationship (i.e., cohabitation versus marriage), Model 3 included number of shared biological children between the couples and finally, Model 4 (Fully Adjusted Model) also included time-independent and time-dependent covariates, specifically the socioeconomic status, number of children, disposable income, education, and age at the beginning of the relationship. To understand the individual variation of the Inter-ROO couples with one Finnish and one non-Finnish partner, we modified the base model (Model 5) by adjusting for gender of the non-Finnish partner in Model 6, then adjusting for number of children and relationship type (cohabitating or married) in Model 7, and finally in Model 8 we adjusted for all the socioeconomic resources.


\section*{Discussion}
In the present study, we have ustilised several modules from Finnish register dataset to understand the partnership dissolution accross different ROOs residing in Finland with the study period spanning 24 years. Along with ROOs we included cohabitation as well as socioeconomic resources of the individuals in the partnership dataset. 

The current study asked the question whether disparities existed among couples residing in Finland belonging to different ROOs. We find disparities exists over time in partnership stability and are substantial but largely explained by socioeconomic factors when fully controlled. After adjusting for 
income, age at the start of partnership, occupation, education and residential status in the final model we find that the Inter-ROO couples are still more likely to separate and couples from ROOs like Baltic Europe, Balkan Europe, Middle East, and Central Europe have lower risk of dissolution compared to Finnish couples. This could be indicative of cultural factors beyond socioeconomic positions. On the other hand separation risks in ROOs like Russia is explained by cohabitation. Overall, we observed that cohabitation was instrumental in dramatically increasing dissolution risk across all groups and this has been observed previously in the literature as well \cite{jalovaara2013socioeconomic}. 
The socioeconomic resources play a complex role in the dissolution of partnerships. We observe striking gender differences in terms of yearly disposable income of the male and the female partner. Higher female income is associated with higher risks of separation while for the male the risk was reduced 
and this observation has also been previously found among Finnish couples as well \cite{jalovaara2003joint}. Although this may reflect traditional gender role expectations, it could also be attributed to the economic costs and benefits of remaining in a relationship. 
If the partners lived in different types of residential areas (i.e., one in a rural area and the other in an urban area) during the same year, they were at a higher risk of union dissolution than partners who lived together in either urban or rural areas. 
 We find that  higher educational attainment, particularly at the doctoral level, is associated with greater partnership stability. All lower education levels show progressively higher dissolution risk. The gradient is particularly steep for females with upper secondary education, indicating that women with lower education face substantially higher dissolution risk compared to their highly educated counterparts. 
 Age at the start of partnership formation is less risky, consistent with maturity and stability associated with older age at union formation. 

We also found significant differences in the divergence between the individual partner effects. Notably, the elevated risk for having a partner with African, Middle Eastern, North African, and South Asian ROO becoming non-significant could be explained through the gender composition. 
The results from Model 6 suggest that couples with non-Finnish male partners have higher dissolution risk when compared with couples having non-Finnish female partner. The reference ROO has a higher number of couples in which the percentage of having a partner with female Russian ROO is higher. Since the risk of having a male non-Finnish partner is associated with a higher risk of dissolution, hence, when it was controlled for in Model 6, the risks became insignificant. In the fully adjusted model results, partners with African, North African and South Asia ROOs 
again show higher risks when compared with the reference group, indicating unmeasured cultural or structural factors beyond socioeconomic position. In all the models cohabitation and number of children have similar effects and this is consistent with past literature. Interestingly, the income and age of the partners are also similar with high earning female having high risk of dissolution and opposite effect for high earning males. Partners starting their relationship at older ages also have lower risks of separation. 

The results presented in our study display key patterns regarding how different ROOs influence partnership stability, providing valuable insights into the heterogeneity of breakup risks across different inter-ethnic couple types. One of the limitations of the study is that while using ROO allowed us to capture the differences across the groups, within-group heterogeneity may still be obscured. This could be mitigated in future studies by using language as a proxy for the dominant culture associated within those regions. It was not possible to study these differences in the current study, but this may be a direction for future research. Another, limitation of the study is that Cox models used in the manuscript assume that the hazard ratios associated with each covariate remains constant across the whole duration of the union. This assumption is unlikely to hold in the present data due to dissolutions being strongly concentrated in the early years of a partnership especially for cohabitating couples \cite{jalovaara2013socioeconomic}. Additionally, relative differences between groups may change with time rather than remaining fixed. Thus, the estimated hazard ratios should be interpreted as overall summaries of the relative hazards across the observation period rather than as constant effects over time. We have added the Kaplan–Meier survival curves for the base Models 1 and 5 (Fig. \ref{fig:km_curves} in the appendix), to show the differences in partnership stability between the different ROOs over time. Nevertheless, future studies could benefit from modelling time-varying effects to better capture the temporal dynamics of separation hazards.
Another factor that could be explored further is how risks of dissolution are shaped by migration among the Inter-ROO unions since many immigrate to Finland due to having a partner in the country and modelling this explicitly is beyond the scope of the current study \cite{mansfeld2023international}.




\backmatter





\section*{Acknowledgements}
C.R., K.B., A.R. and K.K. acknowledge support from NordForsk Programme for Interdisciplinary
Research project “The Network Dynamics of Ethnic Integration”.





\begin{appendices}

\section{Figures}
\begin{figure}[h]
    \centering
    \includegraphics[width= 0.8\textwidth]{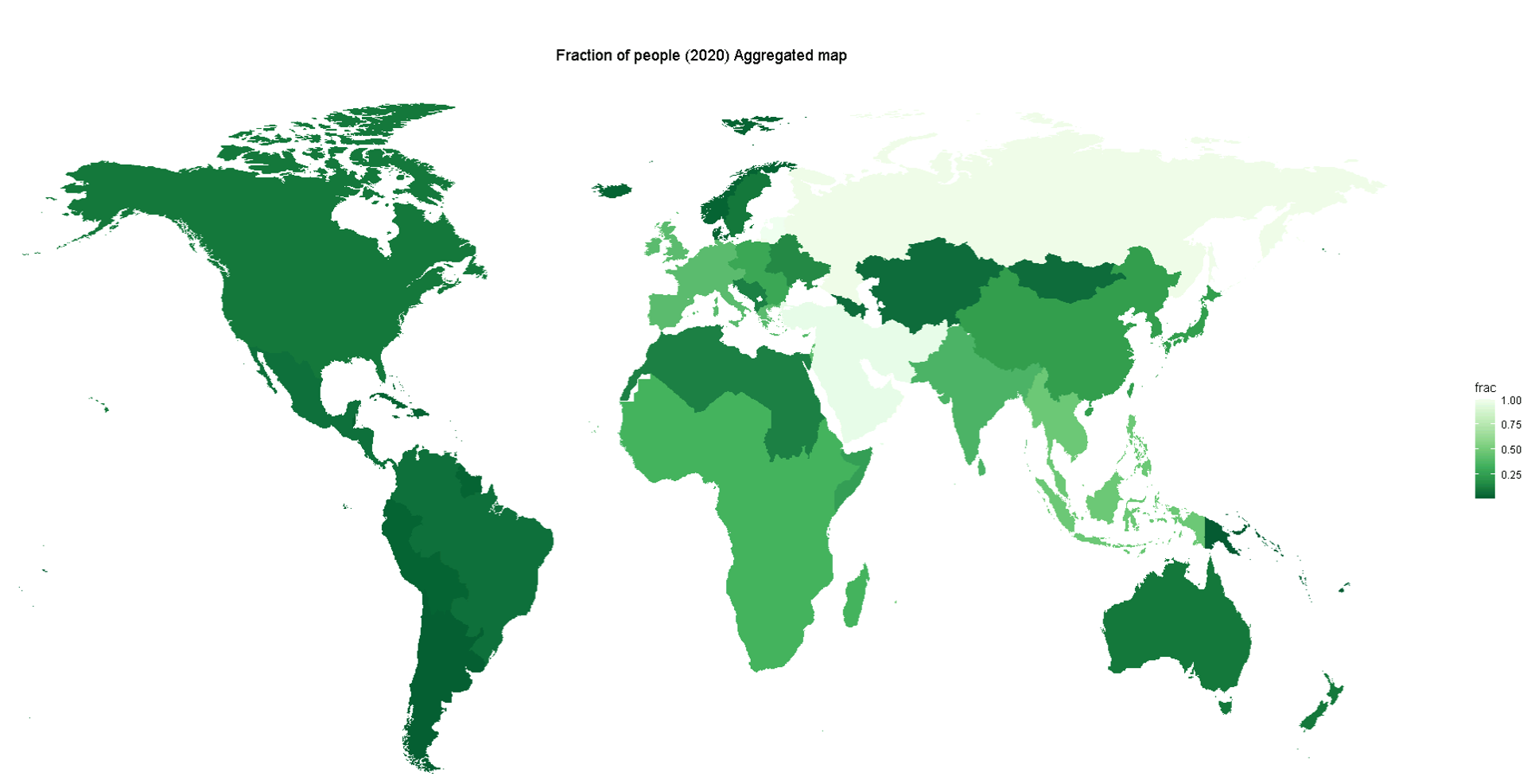}
    \caption{The aggredated map showing the numbers of different origin group. Lighter colour indicates the highest concentration while darker colour indicates lower concentration.}
    \label{fig:COE_map}
\end{figure}

\begin{figure}[h]
    \centering
    \includegraphics[width= 0.7\textwidth]{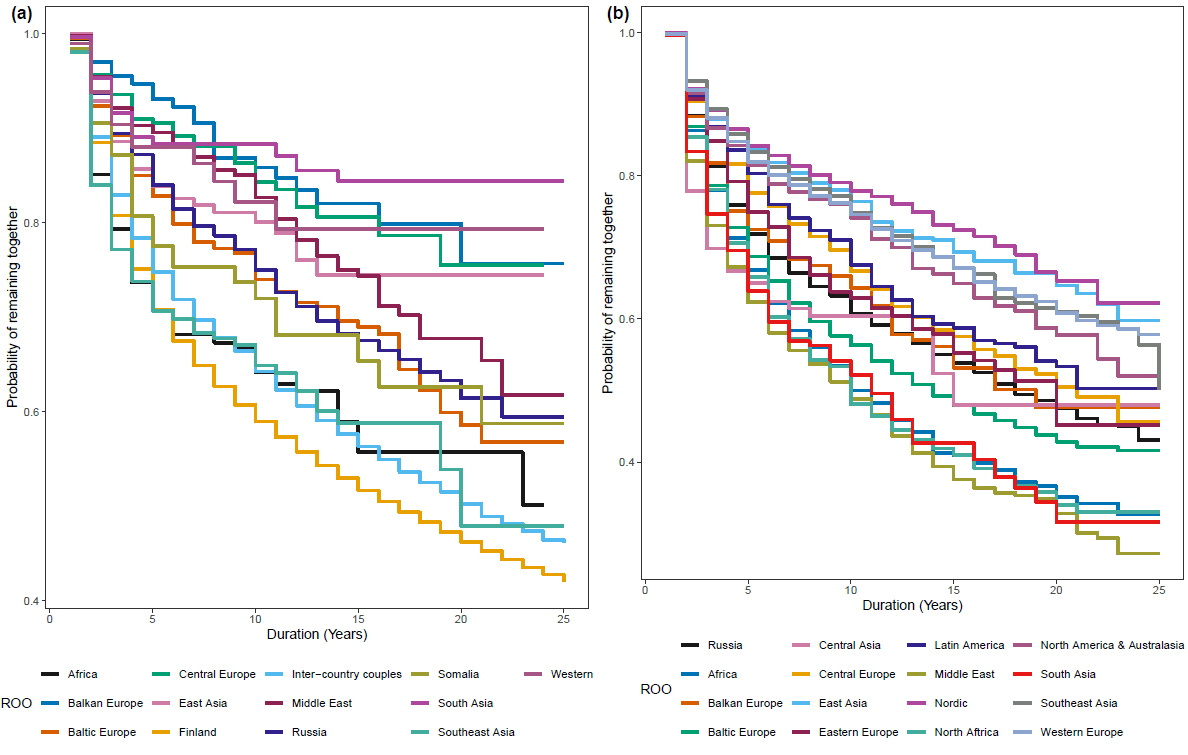}
    \caption{The Kaplan–Meier survival curves for Models 1 and 5 are shown in (a) and (b) respectively. }
        \label{fig:km_curves}
\end{figure}

\section{Tables}\label{secA1}
\begin{table}
\caption{Country classification into aggregated regions. This classification table is adapted from \cite{bhattacharya2024urban}.}
\begin{tabular}{@{}p{10cm} p{4cm} r@{}}
\toprule
\textbf{Country of origin (COO)}  & \textbf{Region of origin (ROO)}       \\ \midrule
Angola, Benin, Botswana, Burkina faso, Burundi, Cameroon, Cape verde, Central African Republic, Chad, Comoros, Congo, Cote D Ivoire, Saint Helena, Djibouti, DRC , Equatorial Guinea, Eritrea, Eswatini, Ethiopia, Gabon, Gambia, Ghana,Guinea, Guinea Bissau, Kenya, Lesotho, Liberia, Madagascar, Malawi, Mali, Mauritiana, Mozambique, Namibia, Niger, Nigeria, Rwanda, Sao Tom'e \& Principe, Senegal, Sierra Leone, South Africa, South Sudan, Tanzania, Togo, Uganda, Zamibia, Zimbabwe & Africa                     \\  \midrule

Armenia, Azerbaijan, Georgia, Kazakhstan, Kyrgyzstan, Mongolia, Tajikstan, Turkmenistan, Uzbekistan & Central Asia               \\
 \midrule
China, Hong Kong, Japan, Macau, North Korea, Singapore, Taiwan, South Korea  & East Asia                  \\
 \midrule
Bangladesh, Bhutan, India, Nepal, Pakistan, Sri Lanka   & South Asia                 \\
 \midrule
Cambodia, Brunei, East Timor, Indonesia, Laos, Malaysia, Maldives, Mauritius, Myanmar, Philippines, Seychelles, Thailand, Vietnam    & South East Asia            \\
 \midrule
Albania, Bosnia-Herzegovania, Croatia, Montenegro, North Macedonia, Serbia, Slovenia, Yugoslavia   & Balkan Europe              \\
 \midrule
Latvia, Lithuania, Estonia & Baltic Europe              \\
 \midrule
Bulgaria, Czech Republic, Hungary, Poland, Romania, Slovakia & Central Europe             \\
 \midrule
Belarus,  Moldova, Ukraine    & Eastern Europe             \\
 \midrule
Andorra, Austria, Belgium, Cyprus, France, Germany, Greece, Ireland,  Israel, Italy, Liechtenstein, Malta, Monaco, Nethderlands, Portugal, San Marino, Spain, Switzerland, United Kingdom    & Western Europe             \\
 \midrule
Finland   & Finland                    \\
 \midrule
Antigua-Barbados, Bahamas, Barbados, Belize, Bermuda, Bolivia, Cuba, Dominica, Dominican Republic, Ecuador, Grenada, Guyana, Haiti, Jamaica, Peru, Puerto Rico, Saint Lucia, St. Kitts \& Nevis, St. Vincent \& Grenadines, Saint Martin, Suriname, Trinidad-Tobago, Virgin Islands, Brazil, Colombia, Costa Rica, El Salvador, Guatemala, Honduras, Mexico, Nicaragua, Panama, Paraguay, Venezuela, Argentina, Chile, Uruguay    & Latin America              \\
 \midrule
Algeria,  Egypt, Libya, Morocco, Sudan, Tunisia    & North Africa               \\
 \midrule
Afghanistan, Bahrain, Iran, Iraq, Jordan, Kuwait, Lebanon, Oman, Palestine, Qatar, Saudi Arabia, Syria, Turkey, United Arab, Emirates, Yemen   & Middle East                \\
 \midrule
Australia, Canada, New Zealand, United States of America     & North America \& Australia \\
 \midrule
American Samoa, Federated States of Micronesia, Fiji, Guam, Kiribati, Marshall Islands, Nauru, Northern Mariana Islands, Palau, Papua-New Guinea, Samoa, Solomon Islands, Tonga, Vanuatu  
& Pacific Islands            \\
 \midrule
Russia 
& Russia                     \\
 \midrule
Denmark, Greenland, Iceland, Norway, Sweden      & Nordic                     \\  \midrule
Somalia                                                                                                    & Somalia                    \\ \bottomrule
\end{tabular}
\label{tab:groupings}
\end{table}

\begin{table}[]
\caption{Examples of occupation types described in the Finnish register as a socio-economic group of the individuals}
\begin{tabular}{@{}p{4cm} p{10cm} r@{}}
\toprule
\textbf{Occupation type}  & \textbf{Examples}       \\ \midrule
Self-employed persons & Farmers and forestry entrepreneurs, Self employed persons                 \\  \midrule

Upper-level employees & Senior officials and upper management, Senior officals and employees in research and planning, Senior officials and employees in education and training, Other senior officials and employees             \\
 \midrule
 Lower-level employees & Supervisors, Clerical and sales workers, independent work, routine works, Other low level employees
         \\
         \midrule
Manual workers & Workers in agriculture, forestry and commercial fishing, Manufacturing workers, Other production workers, Distribution and service workers, Other workers\\
\midrule
Others & Unemployed, Employed whose profession is unknown, Other outside the labour force ( homemakers etc.), unknown \\
         \bottomrule
\end{tabular}
\label{tab:workers}
\end{table}

\begin{table}[h]
\caption{\textbf{The event info for all 799,533 couples used in models 1-4.}}
\begin{tabular}{@{}llllllll@{}}
\toprule
       & \multicolumn{3}{c}{Married} & \multicolumn{3}{c}{Cohabitation} \\ \midrule
              & Total & Split     & Not split & Total  &  Split & Not split   \\ \midrule  
All ROO & 373,988 & 79,416 & 294,572 & 425,545 & 265,378 & 160,167 \\ \\
Finland            &  354,062 & 75,444   & 278,618     &  412,910 &  258,216   & 154,694  \\
Inter-ROO couples & 16,517 & 3,501    & 13,016    & 11,281  &  6,451    & 4,830\\
Africa           &  222   & 29       & 193        & 134  &    92  &   42 \\
Balkan Europe   &  118    & 13        & 105         &  17 &   9  &  8  \\
Baltic Europe    & 369    & 48       & 321      &  322 &  130    &  192  \\
Central Europe   & 176    & 13        & 163        &  75 &  27    & 48  \\
Middle East       &  407  & 65       & 342         &  74 &  38   & 36\\
East Asia       &  151    & 13        & 138       &  45 &   26    &   19 \\
Russia             & 1,345  & 235       & 1,110        & 397  &  237   & 160\\
South Asia        & 263   & 8        & 255      & 56  &    32    &  24\\
Southeast Asia   &   208  & 29       & 179      & 160  &   88     &  72 \\
Somalia         &   92   & 15        & 77          & 35  &  20  & 15   \\
Western Europe    &  58  & 3        & 55          &  39 &  12  &   27 \\

 \bottomrule
\end{tabular}
\end{table}
\label{tab:event_info}

\begin{table}[h]
\caption{\textbf{The event info for all 26,101 couples used in models 5-8.}}
\begin{tabular}{@{}llllllll@{}}
\toprule
       & \multicolumn{3}{c}{Married} & \multicolumn{3}{c}{Cohabitation} \\ \midrule
              & Total & Split     & Not split & Total  &  Split & Not split   \\ \midrule  
All ROO & 15,469 & 3,292 & 12,177 & 10,632 & 6,061 & 4,571 \\ \\
Africa           &  801   & 283       & 518        & 558  &    365  &   193 \\
Balkan Europe   &  181    & 37        & 144         &  2,173 &   1262  &  911  \\
Baltic Europe    & 1,679    & 369       & 1310      &  2,173 &  1262    &  911  \\
Central Asia & 78 &  11 & 67 & 71 & 50 & 21 \\
Central Europe   & 712    & 140        & 572        &  497 &  261    & 236  \\
Eastern Europe & 317 & 64 & 253 & 166 & 99 & 67 \\
Latin America & 897 & 206 & 691 & 347 & 200 & 147 \\
Middle East       &  726  & 210       & 516         &  700 &  478   & 222\\
Nordic & 641 & 79 & 562 & 472 & 187 & 285 \\
North Africa & 407 & 77 & 230 & 155 & 121 & 34 \\
North America \& Australasia & 527 & 96 & 431 & 209 & 113 & 96 \\
East Asia       &  815    & 115        & 700       &  262 &   150    &   112 \\
Russia             &  3,327 &    844    &  2,483     & 2,304  & 1,428    &  876\\
South Asia        & 305   & 96        & 209      & 218  &    145    &  73\\
Southeast Asia   &   1,850  & 283       & 1,567 & 743  &   370     &  373 \\
Western Europe    &  2,206  & 282        & 1,924          &  1,605 &  748  &   857 \\

 \bottomrule
\end{tabular}
\end{table}
\label{tab:event_info_partnerCOE}

\begin{table}[h]
\caption{\textbf{Interaction Effects: ROO × Cohabitation from Model 2, Model 3 and Model 4}. }
\begin{tabular}{llclclc}
\toprule
\textbf{Interaction Term}  & \multicolumn{2}{c}{\textbf{Model 2}} & \multicolumn{2}{c}{\textbf{Model 3}}  & \multicolumn{2}{c}{\textbf{Model 4}} \\
& \multicolumn{2}{c}{( + Cohabitation/Marriage)} & \multicolumn{2}{c}{(+ Children)} & \multicolumn{2}{c}{(+ Socioeconomic)} \\
\cmidrule(lr){2-3} \cmidrule(lr){4-5} \cmidrule(lr){6-7} 
& \textbf{HR} & \textbf{95\% CI} & \textbf{HR} & \textbf{95\% CI} & \textbf{HR} & \textbf{95\% CI} \\
\midrule
Inter-RO couples × Cohabitation & 0.95* & (0.91, 0.99) & 0.99 & (0.95, 1.03) & 0.99  & (0.95, 1.03) \\
Baltic Europe × Cohabitation & 0.85 & (0.61, 1.18)  & 0.86 & (0.62, 1.20)  & 1.06 &(0.76, 1.47)   \\
Southeast Asia × Cohabitation & 1.61* & (1.06, 2.45)  &  1.58* & (1.04, 2.40) & 2.22*** & (1.46, 3.37)  \\
Russia × Cohabitation         & 1.21* & (1.01, 1.45) & 1.25* & (1.04, 1.50) & 1.34** & (1.12, 1.61) \\
Balkan Europe × Cohabitation & 1.42 & (0.61, 3.33) &  1.46& (0.62, 3.41)   & 1.43 & (0.61, 3.35) \\
Somalia × Cohabitation       & 1.83 &  (0.94, 3.58) & 1.59 & (0.81, 3.11) & 2.02* & (1.03, 3.94)  \\
Middle East × Cohabitation    & 1.22& (0.82, 1.82) &  1.26& (0.85, 1.88) & 1.86**  & (1.24, 2.77) \\
Western Europe × Cohabitation & 1.48 & (0.42, 5.24) & 1.57 & (0.44, 5.56) & 2.31 &  (0.65, 8.18) \\
Africa × Cohabitation          & 2.35*** & (1.55, 3.57) & 2.29*** & (1.51, 3.47) & 2.92*** & (1.92, 4.43) \\
Central Europe × Cohabitation & 1.26 & (0.65, 2.44) & 1.27& (0.66, 2.46) & 1.27 & (0.66, 2.47) \\
East Asia × Cohabitation       & 3.11*** &  (1.60, 6.05) & 3.02** & (1.55, 5.87) & 3.38*** & (1.74, 6.57)  \\

\bottomrule
\end{tabular}
\label{tab:model1to4_interaction}
\end{table}

\begin{table}[h]
\caption{\textbf{Interaction Effects: ROO of Non-Finnish partner × Cohabitation from Model 7 and Model 8}. }
\begin{tabular}{llclc}
\toprule
\textbf{Interaction Term}   & \multicolumn{2}{c}{\textbf{Model 7}}  & \multicolumn{2}{c}{\textbf{Model 8}} \\
& \multicolumn{2}{c}{( + Cohabitation + children)} & \multicolumn{2}{c}{(+ Socioeconomic)} \\
\cmidrule(lr){2-3} \cmidrule(lr){4-5} 
& \textbf{HR} & \textbf{95\% CI} & \textbf{HR} & \textbf{95\% CI} \\
\midrule
Africa × Cohabitation &   0.63*** & (0.53, 0.75)    &  0.82*  & (0.68, 0.98)\\
Balkan Europe × Cohabitation&  1.02  &  (0.69, 1.52)   &  1.27  & (0.85, 1.89)  \\
Baltic Europe × Cohabitation &   0.95 &  (0.82, 1.10)   & 1.11   & (0.96, 1.28) \\
Central Asia × Cohabitation   &  2.79**  & (1.45, 5.39)    & 2.82**   & (1.46, 5.46) \\
Central Europe × Cohabitation   &  0.88 &  (0.71, 1.10)   & 1.03    & (0.83, 1.29) \\
East Asia × Cohabitation  &  1.49**   &   (1.15, 1.93)  & 1.91***   & (1.48, 2.48)\\
Eastern Europe × Cohabitation &  1.02  &  (0.74, 1.42) & 1.09  & (0.79, 1.52) \\
Latin America × Cohabitation  & 0.86   & (0.69, 1.06)    & 1.17   &(0.94, 1.45)\\
Middle East × Cohabitation & 0.88   &  (0.73, 1.05)  &  1.07  & (0.89, 1.29)\\
Nordic × Cohabitation    &  0.96  &  (0.73, 1.27)   &  1.38*  & (1.04, 1.82) \\
North Africa × Cohabitation  &   0.62*** &  (0.48, 0.79)   &  0.75*  &  (0.59, 0.96)  \\
North America \& Australasia  × Cohabitation  &   1.19 &  (0.89, 1.58)   & 1.61**   & (1.20, 2.14) \\
South Asia × Cohabitation &  0.85  &   (0.65, 1.12)  &  1.10  & (0.84, 1.45) \\
Southeast Asia × Cohabitation & 1.18   &   (0.99, 1.40)  &  1.35**  &  (1.13, 1.61)\\
Western Europe × Cohabitation &  1.15  &  (0.98, 1.36)   &  1.46***  & (1.24, 1.72) \\
\bottomrule
\end{tabular}
\label{tab:model5to8_interaction}
\end{table}

\end{appendices}

\newpage

\bibliography{journal_of_computational_social_science/sn-article-template/sn-bibliography.bib}

\begin{thebibliography}{10}
\urlstyle{rm}
\expandafter\ifx\csname url\endcsname\relax
  \def\url#1{\texttt{#1}}\fi
\expandafter\ifx\csname urlprefix\endcsname\relax\def\urlprefix{URL }\fi
\expandafter\ifx\csname doiprefix\endcsname\relax\def\doiprefix{DOI: }\fi
\providecommand{\bibinfo}[2]{#2}
\providecommand{\eprint}[2][]{\url{#2}}

\bibitem{roenneberg2007human}
\bibinfo{author}{Roenneberg, T.}, \bibinfo{author}{Kumar, C.} \&
  \bibinfo{author}{Merrow, M.}
\newblock \bibinfo{journal}{\bibinfo{title}{The human circadian clock entrains
  to sun time}}.
\newblock {\emph{\JournalTitle{Current Biology}}}
  \textbf{\bibinfo{volume}{17}}, \bibinfo{pages}{R44--R45},
  \doiprefix\url{https://doi.org/10.1016/j.cub.2006.12.011}
  (\bibinfo{year}{2007}).

\bibitem{roenneberg2003art}
\bibinfo{author}{Roenneberg, T.}, \bibinfo{author}{Daan, S.} \&
  \bibinfo{author}{Merrow, M.}
\newblock \bibinfo{journal}{\bibinfo{title}{The art of entrainment}}.
\newblock {\emph{\JournalTitle{Journal of biological rhythms}}}
  \textbf{\bibinfo{volume}{18}}, \bibinfo{pages}{183--194},
  \doiprefix\url{https://doi.org/10.1177/0748730403018003001}
  (\bibinfo{year}{2003}).

\bibitem{sack2007circadian}
\bibinfo{author}{Sack, R.~L.} \emph{et~al.}
\newblock \bibinfo{journal}{\bibinfo{title}{Circadian rhythm sleep disorders:
  part i, basic principles, shift work and jet lag disorders}}.
\newblock {\emph{\JournalTitle{Sleep}}} \textbf{\bibinfo{volume}{30}},
  \bibinfo{pages}{1460--1483},
  \doiprefix\url{https://doi.org/10.1093/sleep/30.11.1460}
  (\bibinfo{year}{2007}).

\bibitem{duffy2009effect}
\bibinfo{author}{Duffy, J.~F.} \& \bibinfo{author}{Czeisler, C.~A.}
\newblock \bibinfo{journal}{\bibinfo{title}{Effect of light on human circadian
  physiology}}.
\newblock {\emph{\JournalTitle{Sleep medicine clinics}}}
  \textbf{\bibinfo{volume}{4}}, \bibinfo{pages}{165--177},
  \doiprefix\url{https://doi.org/10.1016/j.jsmc.2009.01.004}
  (\bibinfo{year}{2009}).

\bibitem{roennenbergAge}
\bibinfo{author}{Roenneberg, T.} \emph{et~al.}
\newblock \bibinfo{journal}{\bibinfo{title}{A marker for the end of
  adolescence}}.
\newblock {\emph{\JournalTitle{Current Biology}}}
  \textbf{\bibinfo{volume}{17:24}}, \bibinfo{pages}{R1038},
  \doiprefix\url{https://doi.org/10.1016/j.cub.2004.11.039}
  (\bibinfo{year}{2004}).

\bibitem{archer2003length}
\bibinfo{author}{Archer, S.~N.} \emph{et~al.}
\newblock \bibinfo{journal}{\bibinfo{title}{A length polymorphism in the
  circadian clock gene per3 is linked to delayed sleep phase syndrome and
  extreme diurnal preference}}.
\newblock {\emph{\JournalTitle{Sleep}}} \textbf{\bibinfo{volume}{26}},
  \bibinfo{pages}{413--415},
  \doiprefix\url{https://doi.org/10.1093/sleep/26.4.413}
  (\bibinfo{year}{2003}).

\bibitem{toh2001hper2}
\bibinfo{author}{Toh, K.~L.} \emph{et~al.}
\newblock \bibinfo{journal}{\bibinfo{title}{An hper2 phosphorylation site
  mutation in familial advanced sleep phase syndrome}}.
\newblock {\emph{\JournalTitle{Science}}} \textbf{\bibinfo{volume}{291}},
  \bibinfo{pages}{1040--1043}, \doiprefix\url{10.1126/science.1057499}
  (\bibinfo{year}{2001}).

\bibitem{koskenvuo2007heritability}
\bibinfo{author}{Koskenvuo, M.}, \bibinfo{author}{Hublin, C.},
  \bibinfo{author}{Partinen, M.}, \bibinfo{author}{Heikkil{\"a}, K.} \&
  \bibinfo{author}{Kaprio, J.}
\newblock \bibinfo{journal}{\bibinfo{title}{Heritability of diurnal type: a
  nationwide study of 8753 adult twin pairs}}.
\newblock {\emph{\JournalTitle{Journal of sleep research}}}
  \textbf{\bibinfo{volume}{16}}, \bibinfo{pages}{156--162},
  \doiprefix\url{https://doi.org/10.1111/j.1365-2869.2007.00580.x}
  (\bibinfo{year}{2007}).

\bibitem{Horne1976MEQ}
\bibinfo{author}{Horne, J.~A.} \& \bibinfo{author}{{\"O}stberg, O.}
\newblock \bibinfo{journal}{\bibinfo{title}{A self-assessment questionnaire to
  determine morningness–eveningness in human circadian rhythms}}.
\newblock {\emph{\JournalTitle{Int. J. Chronobiol.}}}
  \textbf{\bibinfo{volume}{4(2)}}, \bibinfo{pages}{97–110}
  (\bibinfo{year}{1976}).

\bibitem{gale1998larks}
\bibinfo{author}{Gale, C.} \& \bibinfo{author}{Martyn, C.}
\newblock \bibinfo{journal}{\bibinfo{title}{Larks and owls and health, wealth,
  and wisdom}}.
\newblock {\emph{\JournalTitle{Bmj}}} \textbf{\bibinfo{volume}{317}},
  \bibinfo{pages}{1675--1677},
  \doiprefix\url{https://doi.org/10.1136/bmj.317.7174.1675}
  (\bibinfo{year}{1998}).

\bibitem{jonesGenome}
\bibinfo{author}{Jones, S.~E.}, \bibinfo{author}{Lane, J.~M.},
  \bibinfo{author}{Wood, A.~R.} \emph{et~al.}
\newblock \bibinfo{journal}{\bibinfo{title}{Genome-wide association analyses of
  chronotype in 697,828 individuals provides insights into circadian rhythms}}.
\newblock {\emph{\JournalTitle{Nat. Commun.}}} \textbf{\bibinfo{volume}{10}},
  \bibinfo{pages}{343},
  \doiprefix\url{https://doi.org/10.1038/s41467-018-08259-7}
  (\bibinfo{year}{2019}).

\bibitem{merikantoDepression}
\bibinfo{author}{Merikanto, I.} \emph{et~al.}
\newblock \bibinfo{journal}{\bibinfo{title}{Evening types are prone to
  depression}}.
\newblock {\emph{\JournalTitle{Chronobiology International}}}
  \textbf{\bibinfo{volume}{30:5}}, \bibinfo{pages}{719--725},
  \doiprefix\url{https://doi.org/10.3109/07420528.2013.784770}
  (\bibinfo{year}{2013}).

\bibitem{FacerSports}
\bibinfo{author}{Facer-Childs, E.~R.}, \bibinfo{author}{Boiling, S.} \&
  \bibinfo{author}{Balanos, G.~M.}
\newblock \bibinfo{journal}{\bibinfo{title}{The effects of time of day and
  chronotype on cognitive and physical performance in healthy volunteers}}.
\newblock {\emph{\JournalTitle{Sports Medicine - Open}}}
  \textbf{\bibinfo{volume}{4:47}},
  \doiprefix\url{https://doi.org/10.1186/s40798-018-0162-z}
  (\bibinfo{year}{2018}).

\bibitem{tillclockcycle}
\bibinfo{author}{Roenneberg, T.}, \bibinfo{author}{Wirz-Justice, A.} \&
  \bibinfo{author}{Merrow, M.}
\newblock \bibinfo{journal}{\bibinfo{title}{Life between clocks: Daily temporal
  patterns of human chronotypes}}.
\newblock {\emph{\JournalTitle{Journal of biological rhythms}}}
  \textbf{\bibinfo{volume}{18:1}}, \bibinfo{pages}{80--90},
  \doiprefix\url{https://doi.org/10.1177/0748730402239679}
  (\bibinfo{year}{2003}).

\bibitem{roennenberg2015Mctqmeq}
\bibinfo{author}{Roennenberg, T.}
\newblock \bibinfo{journal}{\bibinfo{title}{Having trouble typing? what on
  earth is chronotype?}}
\newblock {\emph{\JournalTitle{Journal of bilogical rhythms}}}
  \textbf{\bibinfo{volume}{30:6}}, \bibinfo{pages}{487–491},
  \doiprefix\url{https://doi.org/10.1177/0748730415603835}
  (\bibinfo{year}{2015}).

\bibitem{Shahid2011MCTQ}
\bibinfo{author}{Shahid, A.}, \bibinfo{author}{Wilkinson, K.},
  \bibinfo{author}{Marcu, S.} \& \bibinfo{author}{Shapiro, C.~M.}
\newblock \bibinfo{journal}{\bibinfo{title}{Munich chronotype questionnaire
  (mctq). in: Shahid A., Wilkinson K., Marcu S., Shapiro C. (eds)}}.
\newblock {\emph{\JournalTitle{STOP, THAT and One Hundred Other Sleep Scales.
  Springer, New York, NY}}}
  \doiprefix\url{https://doi.org/10.1007/978-1-4419-9893-4_58}
  (\bibinfo{year}{2011}).

\bibitem{jungAge}
\bibinfo{author}{Jung, H.~L.}, \bibinfo{author}{In, S.~K.},
  \bibinfo{author}{Seong, J.~K.}, \bibinfo{author}{Wei, W.} \&
  \bibinfo{author}{Jeanne, F.~D.}
\newblock \bibinfo{journal}{\bibinfo{title}{Change in individual chronotype
  over a lifetime: A retrospective study}}.
\newblock {\emph{\JournalTitle{Sleep Med Res}}} \textbf{\bibinfo{volume}{2}},
  \bibinfo{pages}{48--53},
  \doiprefix\url{https://doi.org/10.17241/smr.2011.2.2.48}
  (\bibinfo{year}{2011}).

\bibitem{rodrigues2016morningness}
\bibinfo{author}{Rodrigues, P.~F.} \emph{et~al.}
\newblock \bibinfo{journal}{\bibinfo{title}{Morningness--eveningness
  preferences in portuguese adolescents: Adaptation and psychometric validity
  of the h\&o questionnaire}}.
\newblock {\emph{\JournalTitle{Personality And Individual Differences}}}
  \textbf{\bibinfo{volume}{88}}, \bibinfo{pages}{62--65},
  \doiprefix\url{https://doi.org/10.1016/j.paid.2015.08.048}
  (\bibinfo{year}{2016}).

\bibitem{adan2002gender}
\bibinfo{author}{Adan, A.} \& \bibinfo{author}{Natale, V.}
\newblock \bibinfo{journal}{\bibinfo{title}{Gender differences in
  morningness-eveningness preference}}.
\newblock {\emph{\JournalTitle{Chronobiology International}}}
  \textbf{\bibinfo{volume}{19}}, \bibinfo{pages}{709--720},
  \doiprefix\url{https://doi.org/10.1081/CBI-120005390} (\bibinfo{year}{2002}).

\bibitem{blondelMobiledata}
\bibinfo{author}{Blondel, V.} \emph{et~al.}
\newblock \emph{\bibinfo{title}{Mobile Phone Data for Development: Analysis of
  Mobile Phone Datasets for the Development of Ivory Coast}}
  (\bibinfo{publisher}{MIT Media Lab}, \bibinfo{year}{2013}).

\bibitem{pentlandmobiledata}
\bibinfo{author}{Eagle, N.} \& \bibinfo{author}{Pentland, A.}
\newblock \bibinfo{journal}{\bibinfo{title}{Reality mining: sensing complex
  social systems}}.
\newblock {\emph{\JournalTitle{Personal and Ubiquitous Computing}}}
  \textbf{\bibinfo{volume}{10}}, \bibinfo{pages}{255--268},
  \doiprefix\url{https://doi.org/10.1007/s00779-005-0046-3}
  (\bibinfo{year}{2006}).

\bibitem{pentlandbook}
\bibinfo{author}{Pentland, A.}
\newblock \emph{\bibinfo{title}{Social Physics: How Social Networks Can Make Us
  Smarter}} (\bibinfo{publisher}{Penguin, New york}, \bibinfo{year}{2015}).

\bibitem{OnnelaMobiledata}
\bibinfo{author}{Onnela, J.~P.} \emph{et~al.}
\newblock \bibinfo{journal}{\bibinfo{title}{Structure and tie strengths in
  mobile communication networks}}.
\newblock {\emph{\JournalTitle{PNAS}}} \textbf{\bibinfo{volume}{104 (18)}},
  \bibinfo{pages}{7332--7336},
  \doiprefix\url{https://doi.org/10.1073/pnas.0610245104}
  (\bibinfo{year}{2007}).

\bibitem{kunalreview}
\bibinfo{author}{Bhattacharya, K.} \& \bibinfo{author}{Kaski, K.}
\newblock \bibinfo{journal}{\bibinfo{title}{Social physics: uncovering human
  behaviour from communication}}.
\newblock {\emph{\JournalTitle{Advances in Physics: X}}}
  \textbf{\bibinfo{volume}{4:1}}, \bibinfo{pages}{1527723},
  \doiprefix\url{https://doi.org/10.1080/23746149.2018.1527723}
  (\bibinfo{year}{2018}).

\bibitem{miritelloMobiledata}
\bibinfo{author}{Miritello, G.} \emph{et~al.}
\newblock \bibinfo{journal}{\bibinfo{title}{Time as a limited resource:
  Communication strategy in mobile phone networks}}.
\newblock {\emph{\JournalTitle{Social Networks}}}
  \textbf{\bibinfo{volume}{35:1}}, \bibinfo{pages}{89--95},
  \doiprefix\url{https://doi.org/10.1016/j.socnet.2013.01.003}
  (\bibinfo{year}{2013}).

\bibitem{mikaelaLink}
\bibinfo{author}{Fudolig, M. I.~D.}, \bibinfo{author}{Bhattacharya, K.},
  \bibinfo{author}{Monsivais, D.}, \bibinfo{author}{Jo, H.~H.} \&
  \bibinfo{author}{Kaski, K.}
\newblock \bibinfo{journal}{\bibinfo{title}{Link-centric analysis of variation
  by demographics in mobile phone communication patterns}}.
\newblock {\emph{\JournalTitle{PLOS ONE}}} \textbf{\bibinfo{volume}{15(1)}},
  \bibinfo{pages}{e0227037},
  \doiprefix\url{https://doi.org/10.1371/journal.pone.0227037}
  (\bibinfo{year}{2020}).

\bibitem{mikaelaCloseness}
\bibinfo{author}{Fudolig, M. I.~D.}, \bibinfo{author}{Monsivais, D.},
  \bibinfo{author}{Bhattacharya, K.}, \bibinfo{author}{Jo, H.~H.} \&
  \bibinfo{author}{Kaski, K.}
\newblock \bibinfo{journal}{\bibinfo{title}{Different patterns of social
  closeness observed in mobile phone communication}}.
\newblock {\emph{\JournalTitle{Journal of Computational Social Science}}}
  \textbf{\bibinfo{volume}{3}}, \bibinfo{pages}{1--17},
  \doiprefix\url{https://doi.org/10.1007/s42001-019-00054-8}
  (\bibinfo{year}{2020}).

\bibitem{kunalFamilies}
\bibinfo{author}{Bhattacharya, K.} \emph{et~al.}
\newblock \bibinfo{journal}{\bibinfo{title}{Network of families in a
  contemporary population: regional and cultural assortativity}}.
\newblock {\emph{\JournalTitle{EPJ Data Science}}}
  \textbf{\bibinfo{volume}{7}}, \bibinfo{pages}{9},
  \doiprefix\url{https://doi.org/10.1140/epjds/s13688-018-0137-9}
  (\bibinfo{year}{2018}).

\bibitem{mikaelaStrongTies}
\bibinfo{author}{Fudolig, M. I.~D.}, \bibinfo{author}{Monsivais, D.},
  \bibinfo{author}{Bhattacharya, K.}, \bibinfo{author}{Jo, H.-H.} \&
  \bibinfo{author}{Kaski, K.}
\newblock \bibinfo{journal}{\bibinfo{title}{Internal migration and mobile
  communication patterns among pairs with strong ties}}.
\newblock {\emph{\JournalTitle{EPJ Data Science}}}
  \textbf{\bibinfo{volume}{10}}, \bibinfo{pages}{1--21} (\bibinfo{year}{2021}).

\bibitem{kunalMigration}
\bibinfo{author}{Ghosh, A.} \emph{et~al.}
\newblock \bibinfo{journal}{\bibinfo{title}{Migration patterns of parents,
  children and siblings: Evidence for patrilocality in contemporary finland}}.
\newblock {\emph{\JournalTitle{Population, Space and Place}}}
  \textbf{\bibinfo{volume}{25}}, \bibinfo{pages}{e2208} (\bibinfo{year}{2019}).

\bibitem{grantzcovid}
\bibinfo{author}{Grantz, K.~H.} \emph{et~al.}
\newblock \bibinfo{journal}{\bibinfo{title}{The use of mobile phone data to
  inform analysis of covid-19 pandemic epidemiology}}.
\newblock {\emph{\JournalTitle{Nature Communications}}}
  \textbf{\bibinfo{volume}{11}}, \bibinfo{pages}{4961},
  \doiprefix\url{https://doi.org/10.1038/s41467-020-18190-5}
  (\bibinfo{year}{2020}).

\bibitem{monsivais2017seasonal}
\bibinfo{author}{Monsivais, D.}, \bibinfo{author}{Bhattacharya, K.},
  \bibinfo{author}{Ghosh, A.}, \bibinfo{author}{Dunbar, R.~I.~M.} \&
  \bibinfo{author}{Kaski, K.}
\newblock \bibinfo{journal}{\bibinfo{title}{Seasonal and geographical impact on
  human resting periods}}.
\newblock {\emph{\JournalTitle{Scientific Reports}}}
  \textbf{\bibinfo{volume}{7}}, \bibinfo{pages}{10717},
  \doiprefix\url{https://doi.org/10.1038/s41598-017-11125-z}
  (\bibinfo{year}{2017}).

\bibitem{talayehchronotype}
\bibinfo{author}{Aledavood, T.}, \bibinfo{author}{Lehmann, S.} \&
  \bibinfo{author}{Saramäki, J.}
\newblock \bibinfo{journal}{\bibinfo{title}{Social network differences of
  chronotypes identified from mobile phone data}}.
\newblock {\emph{\JournalTitle{EPJ Data Science}}}
  \textbf{\bibinfo{volume}{7}}, \bibinfo{pages}{46},
  \doiprefix\url{https://doi.org/10.1140/epjds/s13688-018-0174-4}
  (\bibinfo{year}{2018}).

\bibitem{talayehmatrix}
\bibinfo{author}{Aledavood, T.}, \bibinfo{author}{Kivim{\"a}ki, I.},
  \bibinfo{author}{Lehmann, S.} \& \bibinfo{author}{Saram{\"a}ki, J.}
\newblock \bibinfo{journal}{\bibinfo{title}{A non-negative matrix factorization
  based method for quantifying rhythms of activity and sleep and chronotypes
  using mobile phone data}}.
\newblock {\emph{\JournalTitle{arXiv preprint arXiv:2009.09914}}}
  (\bibinfo{year}{2020}).

\bibitem{monsivais2017tracking}
\bibinfo{author}{Monsivais, D.}, \bibinfo{author}{Ghosh, A.},
  \bibinfo{author}{Bhattacharya, K.}, \bibinfo{author}{Dunbar, R.} \&
  \bibinfo{author}{Kaski, K.}
\newblock \bibinfo{journal}{\bibinfo{title}{Tracking urban human activity from
  mobile phone calling patterns}}.
\newblock {\emph{\JournalTitle{Plos Computational Biology}}}
  \textbf{\bibinfo{volume}{13(11)}}, \bibinfo{pages}{e1005824},
  \doiprefix\url{https://doi.org/10.1371/journal.pcbi.1005824}
  (\bibinfo{year}{2017}).

\bibitem{text}
\bibinfo{title}{There were nine billion calls made in total and one billion
  text messages sent by all the users in the dataset. so only one-tenth of the
  total number of the calling activity considered comprise only of text
  messages. since the fraction is quite small we do not expect there to be any
  significant bias in the data for people who prefer texting more than
  calling.}

\bibitem{reynolds2009gaussian}
\bibinfo{author}{Reynolds, D.}
\newblock \bibinfo{journal}{\bibinfo{title}{Gaussian mixture models}}.
\newblock {\emph{\JournalTitle{In: Li S.Z., Jain A.K. (eds) Encyclopedia of
  Biometrics. Springer, Boston, MA.}}} \textbf{\bibinfo{volume}{741}},
  \doiprefix\url{https://doi.org/10.1007/978-1-4899-7488-4_196}
  (\bibinfo{year}{2015}).

\bibitem{aubourg2019measure}
\bibinfo{author}{Aubourg, T.}, \bibinfo{author}{Demongeot, J.},
  \bibinfo{author}{Renard, F.}, \bibinfo{author}{Provost, H.} \&
  \bibinfo{author}{Vuillerme, N.}
\newblock \bibinfo{journal}{\bibinfo{title}{How to measure circadian rhythms of
  activity and their disruptions in humans using passive and unobtrusive
  capture of phone call activity}}.
\newblock {\emph{\JournalTitle{Studies In Health Technology And Informatics}}}
  \textbf{\bibinfo{volume}{264}}, \bibinfo{pages}{1631--1632},
  \doiprefix\url{https://doi.org/10.3233/shti190569} (\bibinfo{year}{2019}).

\bibitem{fabrigar2012EFAbook}
\bibinfo{author}{Fabrigar, L.~R.} \& \bibinfo{author}{Wegener, D.~T.}
\newblock \emph{\bibinfo{title}{Exploratory factor analysis}}
  (\bibinfo{publisher}{Oxford University Press, New York},
  \bibinfo{year}{2012}).

\bibitem{costello2005EFA}
\bibinfo{author}{Costello, A.~B.} \& \bibinfo{author}{Osborne, J.}
\newblock \bibinfo{journal}{\bibinfo{title}{Best practices in exploratory
  factor analysis: four recommendations for getting the most from your
  analysis}}.
\newblock {\emph{\JournalTitle{Practical Assessment, Research, and
  Evaluation}}} \textbf{\bibinfo{volume}{10:7}},
  \doiprefix\url{https://doi.org/10.7275/jyj1-4868} (\bibinfo{year}{2005}).

\bibitem{stephanieKMO}
\bibinfo{author}{Glen, S.}
\newblock \bibinfo{title}{Kaiser - Meyer - Olkin (KMO) test for sampling
  adequacy from statisticshowto.com: Elementary statistics for the rest of us!}
\newblock
  \bibinfo{howpublished}{https://www.statisticshowto.com/kaiser-meyer-olkin/}.

\bibitem{bartlett1950}
\bibinfo{author}{Bartlett, M.~S.}
\newblock \bibinfo{journal}{\bibinfo{title}{Tests of significance in factor
  analysis}}.
\newblock {\emph{\JournalTitle{British Journal of Psychology}}}
  \textbf{\bibinfo{volume}{3}}, \bibinfo{pages}{77--85},
  \doiprefix\url{https://doi.org/10.1111/j.2044-8317.1950.tb00285.x}
  (\bibinfo{year}{1950}).

\bibitem{RevellePsych}
\bibinfo{author}{Revelle, W.}
\newblock \bibinfo{title}{Package ‘psych’}.
\newblock
  \bibinfo{howpublished}{https://cran.r-project.org/web/packages/psych/psych.pdf}
  (\bibinfo{year}{2015}).

\bibitem{thompson2004exploratory}
\bibinfo{author}{Thompson, B.}
\newblock \emph{\bibinfo{title}{Exploratory and confirmatory factor analysis}}
  (\bibinfo{publisher}{American Psychological Association},
  \bibinfo{year}{2004}).

\bibitem{JennrichEBA}
\bibinfo{author}{Jennrich, R.~I.} \& \bibinfo{author}{Bentler, P.~M.}
\newblock \bibinfo{journal}{\bibinfo{title}{Exploratory bi-factor analysis}}.
\newblock {\emph{\JournalTitle{Psychometrika}}}
  \textbf{\bibinfo{volume}{76(4)}}, \bibinfo{pages}{537--549},
  \doiprefix\url{https://doi.org/10.1007/s11336-011-9218-4}
  (\bibinfo{year}{2011}).

\bibitem{reise2010bifactor}
\bibinfo{author}{Reise, S.}, \bibinfo{author}{Moore, T.} \&
  \bibinfo{author}{Haviland, M.}
\newblock \bibinfo{journal}{\bibinfo{title}{Bifactor models and rotations:
  Exploring the extent to which multidimensional data yield univocal scale
  scores}}.
\newblock {\emph{\JournalTitle{Journal of Personality Assessment}}}
  \textbf{\bibinfo{volume}{92(6)}}, \bibinfo{pages}{544–559},
  \doiprefix\url{https://doi.org/10.1007/s11336-011-9218-4}
  (\bibinfo{year}{2010}).

\bibitem{schmidEBA}
\bibinfo{author}{Schmid, J.} \& \bibinfo{author}{Leiman, J.~M.}
\newblock \bibinfo{journal}{\bibinfo{title}{The development of hierarchical
  factor solutions}}.
\newblock {\emph{\JournalTitle{Psychometrika}}} \textbf{\bibinfo{volume}{22}},
  \bibinfo{pages}{53--61}, \doiprefix\url{https://doi.org/10.1007/BF02289209}
  (\bibinfo{year}{1957}).

\bibitem{personalitywebsite}
\bibinfo{title}{Personality project}.
\newblock
  \bibinfo{howpublished}{https://personality-project.org/r/book/Chapter7.pdf}.

\bibitem{foster2008sleep}
\bibinfo{author}{Foster, R.~G.} \& \bibinfo{author}{Roenneberg, T.}
\newblock \bibinfo{journal}{\bibinfo{title}{Human responses to the geophysical
  daily, annual and lunar cycles}}.
\newblock {\emph{\JournalTitle{Current Biology}}}
  \textbf{\bibinfo{volume}{18:17}}, \bibinfo{pages}{R784--R794},
  \doiprefix\url{https://doi.org/10.1016/j.cub.2008.07.003}
  (\bibinfo{year}{2008}).

\bibitem{fischer2017agesex}
\bibinfo{author}{Fischer, D.}, \bibinfo{author}{Lombardi, D.~A.},
  \bibinfo{author}{Marucci-Wellman, H.} \& \bibinfo{author}{Roenneberg, T.}
\newblock \bibinfo{journal}{\bibinfo{title}{Chronotypes in the us - influence
  of age and sex}}.
\newblock {\emph{\JournalTitle{PLoS One}}} \textbf{\bibinfo{volume}{12(6)}},
  \bibinfo{pages}{e0178782},
  \doiprefix\url{https://doi.org/10.1371/journal.pone.0178782}
  (\bibinfo{year}{2017}).

\bibitem{ghoshGender}
\bibinfo{author}{Ghosh, A.}, \bibinfo{author}{Monsivais, D.},
  \bibinfo{author}{Bhattacharya, K.}, \bibinfo{author}{Dunbar, R. I.~M.} \&
  \bibinfo{author}{Kaski, K.}
\newblock \bibinfo{journal}{\bibinfo{title}{Quantifying gender preferences in
  human social interactions using a large cellphone dataset}}.
\newblock {\emph{\JournalTitle{EPJ Data Science}}}
  \textbf{\bibinfo{volume}{8:9}}, \bibinfo{pages}{89--95},
  \doiprefix\url{https://doi.org/10.1140/epjds/s13688-019-0185-9}
  (\bibinfo{year}{2019}).

\bibitem{duffy2001meq}
\bibinfo{author}{Duffy, J.~F.}, \bibinfo{author}{Rimmer, D.~W.} \&
  \bibinfo{author}{Czeisler, C.~A.}
\newblock \bibinfo{journal}{\bibinfo{title}{Association of intrinsic circadian
  period with morningness–eveningness, usual wake time, and circadian
  phase}}.
\newblock {\emph{\JournalTitle{Behav. Neurosci.}}}
  \textbf{\bibinfo{volume}{115(4)}}, \bibinfo{pages}{895–9},
  \doiprefix\url{https://doi.org/10.1037/0735-7044.115.4.895}
  (\bibinfo{year}{2001}).

\bibitem{henson2020meq}
\bibinfo{author}{Henson, J.} \emph{et~al.}
\newblock \bibinfo{journal}{\bibinfo{title}{Physical behaviors and chronotype
  in people with type 2 diabetes}}.
\newblock {\emph{\JournalTitle{BMJ Open Diabetes Res. Care.}}}
  \textbf{\bibinfo{volume}{8(1)}}, \bibinfo{pages}{e001375},
  \doiprefix\url{https://doi.org/10.1136/bmjdrc-2020-001375}
  (\bibinfo{year}{2020}).

\bibitem{judasleepdur}
\bibinfo{author}{Juda, M.}, \bibinfo{author}{Vetter, C.} \&
  \bibinfo{author}{Roenneberg, T.}
\newblock \bibinfo{journal}{\bibinfo{title}{Chronotype modulates sleep
  duration, sleep quality, and social jet lag in shift-workers}}.
\newblock {\emph{\JournalTitle{Journal of Biological rhythms}}}
  \textbf{\bibinfo{volume}{28:2}}, \bibinfo{pages}{141--151},
  \doiprefix\url{https://doi.org/10.1177/0748730412475042}
  (\bibinfo{year}{2013}).

\bibitem{panjeh2020MEQEFA}
\bibinfo{author}{Panjeh, S.} \emph{et~al.}
\newblock \bibinfo{journal}{\bibinfo{title}{What are we measuring with the
  morningness–eveningness questionnaire? exploratory factor analysis across
  four samples from two countries}}.
\newblock {\emph{\JournalTitle{Chronobiology International}}}
  \textbf{\bibinfo{volume}{38(2)}}, \bibinfo{pages}{234--247},
  \doiprefix\url{https://doi.org/10.1080/07420528.2020.1815758}
  (\bibinfo{year}{2021}).

\bibitem{oginska2011can}
\bibinfo{author}{Ogi{\'n}ska, H.}
\newblock \bibinfo{journal}{\bibinfo{title}{Can you feel the rhythm? a short
  questionnaire to describe two dimensions of chronotype}}.
\newblock {\emph{\JournalTitle{Personality and Individual Differences}}}
  \textbf{\bibinfo{volume}{50}}, \bibinfo{pages}{1039--1043},
  \doiprefix\url{https://doi.org/10.1016/j.paid.2011.01.020}
  (\bibinfo{year}{2011}).

\bibitem{randler2016morningness}
\bibinfo{author}{Randler, C.}, \bibinfo{author}{D{\'\i}az-Morales, J.~F.},
  \bibinfo{author}{Rahafar, A.} \& \bibinfo{author}{Vollmer, C.}
\newblock \bibinfo{journal}{\bibinfo{title}{Morningness--eveningness and
  amplitude--development and validation of an improved composite scale to
  measure circadian preference and stability (messi)}}.
\newblock {\emph{\JournalTitle{Chronobiology international}}}
  \textbf{\bibinfo{volume}{33}}, \bibinfo{pages}{832--848},
  \doiprefix\url{https://doi.org/10.3109/07420528.2016.1171233}
  (\bibinfo{year}{2016}).

\bibitem{rodrigues2018initial}
\bibinfo{author}{Rodrigues, P.~F.} \emph{et~al.}
\newblock \bibinfo{journal}{\bibinfo{title}{Initial psychometric
  characterization for the portuguese version of the
  morningness-eveningness-stability-scale improved (messi)}}.
\newblock {\emph{\JournalTitle{Chronobiology international}}}
  \textbf{\bibinfo{volume}{35}}, \bibinfo{pages}{1608--1618},
  \doiprefix\url{https://doi.org/10.1080/07420528.2018.1495646}
  (\bibinfo{year}{2018}).

\bibitem{onnela2016phenotyping}
\bibinfo{author}{Onnela, J.~P.} \& \bibinfo{author}{Rauch, S.~L.}
\newblock \bibinfo{journal}{\bibinfo{title}{Harnessing smartphone-based digital
  phenotyping to enhance behavioral and mental health}}.
\newblock {\emph{\JournalTitle{Neuropsychopharmacology}}}
  \textbf{\bibinfo{volume}{41(7)}}, \bibinfo{pages}{1691--1696},
  \doiprefix\url{https://doi.org/10.1038/npp.2016.7} (\bibinfo{year}{2016}).

\bibitem{huguet2016depression}
\bibinfo{author}{Huguet, A.} \emph{et~al.}
\newblock \bibinfo{journal}{\bibinfo{title}{A systematic review of cognitive
  behavioral therapy and behavioral activation apps for depression}}.
\newblock {\emph{\JournalTitle{PLoS ONE}}} \textbf{\bibinfo{volume}{11(5)}},
  \bibinfo{pages}{e0154248},
  \doiprefix\url{https://doi.org/10.1371/journal.pone.0154248}
  (\bibinfo{year}{2016}).

\end{thebibliography}



\begin{thebibliography}{32}
\ifx \bisbn   \undefined \def \bisbn  #1{ISBN #1}\fi
\ifx \binits  \undefined \def \binits#1{#1}\fi
\ifx \bauthor  \undefined \def \bauthor#1{#1}\fi
\ifx \batitle  \undefined \def \batitle#1{#1}\fi
\ifx \bjtitle  \undefined \def \bjtitle#1{#1}\fi
\ifx \bvolume  \undefined \def \bvolume#1{\textbf{#1}}\fi
\ifx \byear  \undefined \def \byear#1{#1}\fi
\ifx \bissue  \undefined \def \bissue#1{#1}\fi
\ifx \bfpage  \undefined \def \bfpage#1{#1}\fi
\ifx \blpage  \undefined \def \blpage #1{#1}\fi
\ifx \burl  \undefined \def \burl#1{\textsf{#1}}\fi
\ifx \doiurl  \undefined \def \doiurl#1{\url{https://doi.org/#1}}\fi
\ifx \betal  \undefined \def \betal{\textit{et al.}}\fi
\ifx \binstitute  \undefined \def \binstitute#1{#1}\fi
\ifx \binstitutionaled  \undefined \def \binstitutionaled#1{#1}\fi
\ifx \bctitle  \undefined \def \bctitle#1{#1}\fi
\ifx \beditor  \undefined \def \beditor#1{#1}\fi
\ifx \bpublisher  \undefined \def \bpublisher#1{#1}\fi
\ifx \bbtitle  \undefined \def \bbtitle#1{#1}\fi
\ifx \bedition  \undefined \def \bedition#1{#1}\fi
\ifx \bseriesno  \undefined \def \bseriesno#1{#1}\fi
\ifx \blocation  \undefined \def \blocation#1{#1}\fi
\ifx \bsertitle  \undefined \def \bsertitle#1{#1}\fi
\ifx \bsnm \undefined \def \bsnm#1{#1}\fi
\ifx \bsuffix \undefined \def \bsuffix#1{#1}\fi
\ifx \bparticle \undefined \def \bparticle#1{#1}\fi
\ifx \barticle \undefined \def \barticle#1{#1}\fi
\bibcommenthead
\ifx \bconfdate \undefined \def \bconfdate #1{#1}\fi
\ifx \botherref \undefined \def \botherref #1{#1}\fi
\ifx \url \undefined \def \url#1{\textsf{#1}}\fi
\ifx \bchapter \undefined \def \bchapter#1{#1}\fi
\ifx \bbook \undefined \def \bbook#1{#1}\fi
\ifx \bcomment \undefined \def \bcomment#1{#1}\fi
\ifx \oauthor \undefined \def \oauthor#1{#1}\fi
\ifx \citeauthoryear \undefined \def \citeauthoryear#1{#1}\fi
\ifx \endbibitem  \undefined \def \endbibitem {}\fi
\ifx \bconflocation  \undefined \def \bconflocation#1{#1}\fi
\ifx \arxivurl  \undefined \def \arxivurl#1{\textsf{#1}}\fi
\csname PreBibitemsHook\endcsname

\bibitem[\protect\citeauthoryear{Korkiasaari and S{\"o}derling}{2003}]{korkiasaari2003finnish}
\begin{botherref}
\oauthor{\bsnm{Korkiasaari}, \binits{J.}},
\oauthor{\bsnm{S{\"o}derling}, \binits{I.}}:
Finnish emigration and immigration after {World War II}.
Turku: Siirtolaisuusinstituutti
(2003)
\end{botherref}
\endbibitem

\bibitem[\protect\citeauthoryear{Hooghe et~al.}{2008}]{hooghe2008migration}
\begin{barticle}
\bauthor{\bsnm{Hooghe}, \binits{M.}},
\bauthor{\bsnm{Trappers}, \binits{A.}},
\bauthor{\bsnm{Meuleman}, \binits{B.}},
\bauthor{\bsnm{Reeskens}, \binits{T.}}:
\batitle{Migration to european countries: A structural explanation of patterns, 1980--2004}.
\bjtitle{International migration review}
\bvolume{42}(\bissue{2}),
\bfpage{476}--\blpage{504}
(\byear{2008})
\end{barticle}
\endbibitem

\bibitem[\protect\citeauthoryear{Melegh et~al.}{2004}]{melegh2004globalisation}
\begin{bbook}
\bauthor{\bsnm{Melegh}, \binits{A.}},
\bauthor{\bsnm{Kondratieva}, \binits{E.}},
\bauthor{\bsnm{Salmenhaare}, \binits{P.}},
\bauthor{\bsnm{Forsander}, \binits{A.}},
\bauthor{\bsnm{Hablicsek}, \binits{L.}},
\bauthor{\bsnm{Hegyesi}, \binits{A.}}:
\bbtitle{Globalisation, Ethnicity and Migration. The Comparison of Finland, Hungary and Russia}
vol. \bseriesno{7}.
\bpublisher{Working papers on population, family and welfare}, \blocation{???}
(\byear{2004})
\end{bbook}
\endbibitem

\bibitem[\protect\citeauthoryear{Gurak and Caces}{1992}]{gurak1992migration}
\begin{barticle}
\bauthor{\bsnm{Gurak}, \binits{D.T.}},
\bauthor{\bsnm{Caces}, \binits{F.}}:
\batitle{Migration networks and the shaping of migration systems}.
\bjtitle{International migration systems: A global approach}
\bvolume{150},
\bfpage{176}
(\byear{1992})
\end{barticle}
\endbibitem

\bibitem[\protect\citeauthoryear{Pellander}{2016}]{pellander2016gatekeepers}
\begin{bbook}
\bauthor{\bsnm{Pellander}, \binits{S.}}:
\bbtitle{Gatekeepers of the Family: Regulating Family Migration to Finland}.
\bpublisher{University of Helsinki Helsinki}, \blocation{???}
(\byear{2016})
\end{bbook}
\endbibitem

\bibitem[\protect\citeauthoryear{ry}{}]{intercultural_marr}
\begin{botherref}
\oauthor{\bsnm{ry}, \binits{F.}}:
Data on Intercultural Families in Finland.
\url{https://www.familiary.fi/intercultural-families-in-finland.html}
\end{botherref}
\endbibitem

\bibitem[\protect\citeauthoryear{Trigos-Raczkowski et~al.}{2026}]{trigos2026age}
\begin{botherref}
\oauthor{\bsnm{Trigos-Raczkowski}, \binits{C.}},
\oauthor{\bsnm{Wright}, \binits{K.Q.}},
\oauthor{\bsnm{Pitk{\"a}nen}, \binits{J.}},
\oauthor{\bsnm{Loi}, \binits{S.}},
\oauthor{\bsnm{Martikainen}, \binits{P.}},
\oauthor{\bsnm{Moustgaard}, \binits{H.}},
\oauthor{\bsnm{Myrskyl{\"a}}, \binits{M.}}:
Age at first marriage or cohabitation among first-, second-, and 2.5-generation immigrant women, finland 1987--2020.
International Migration Review,
01979183261473319
(2026)
\end{botherref}
\endbibitem

\bibitem[\protect\citeauthoryear{Baiz{\'a}n et~al.}{2004}]{baizan2004interrelations}
\begin{barticle}
\bauthor{\bsnm{Baiz{\'a}n}, \binits{P.}},
\bauthor{\bsnm{Aassve}, \binits{A.}},
\bauthor{\bsnm{Billari}, \binits{F.C.}}:
\batitle{The interrelations between cohabitation, marriage and first birth in germany and sweden}.
\bjtitle{Population and environment}
\bvolume{25}(\bissue{6}),
\bfpage{531}--\blpage{561}
(\byear{2004})
\end{barticle}
\endbibitem

\bibitem[\protect\citeauthoryear{Jalovaara}{2012}]{jalovaara2012socio}
\begin{barticle}
\bauthor{\bsnm{Jalovaara}, \binits{M.}}:
\batitle{Socio-economic resources and first-union formation in finland, cohorts born 1969--81}.
\bjtitle{Population studies}
\bvolume{66}(\bissue{1}),
\bfpage{69}--\blpage{85}
(\byear{2012})
\end{barticle}
\endbibitem

\bibitem[\protect\citeauthoryear{Berrington and Diamond}{1999}]{berrington1999marital}
\begin{barticle}
\bauthor{\bsnm{Berrington}, \binits{A.}},
\bauthor{\bsnm{Diamond}, \binits{I.}}:
\batitle{Marital dissolution among the 1958 british birth cohort: The role of cohabitation}.
\bjtitle{Population Studies}
\bvolume{53}(\bissue{1}),
\bfpage{19}--\blpage{38}
(\byear{1999})
\end{barticle}
\endbibitem

\bibitem[\protect\citeauthoryear{Lainiala and S{\"a}{\"a}v{\"a}l{\"a}}{2013}]{lainiala2013intercultural}
\begin{botherref}
\oauthor{\bsnm{Lainiala}, \binits{L.}},
\oauthor{\bsnm{S{\"a}{\"a}v{\"a}l{\"a}}, \binits{M.}}:
Intercultural marriages and consideration of divorce in finland: Do value differences matter? retrieved from the population research institute helsinki.
Technical report,
Finland, Working paper
(2013)
\end{botherref}
\endbibitem

\bibitem[\protect\citeauthoryear{Airaksinen et~al.}{2023}]{airaksinen2023associations}
\begin{barticle}
\bauthor{\bsnm{Airaksinen}, \binits{J.}},
\bauthor{\bsnm{Aaltonen}, \binits{M.}},
\bauthor{\bsnm{Tarkiainen}, \binits{L.}},
\bauthor{\bsnm{Martikainen}, \binits{P.}},
\bauthor{\bsnm{Latvala}, \binits{A.}}:
\batitle{Associations between cohabitation, marriage, and suspected crime: A longitudinal within-individual study}.
\bjtitle{Journal of Developmental and Life-Course Criminology}
\bvolume{9}(\bissue{1}),
\bfpage{54}--\blpage{70}
(\byear{2023})
\end{barticle}
\endbibitem

\bibitem[\protect\citeauthoryear{Joutsenniemi et~al.}{2006}]{joutsenniemi2006official}
\begin{barticle}
\bauthor{\bsnm{Joutsenniemi}, \binits{K.E.}},
\bauthor{\bsnm{Martelin}, \binits{T.P.}},
\bauthor{\bsnm{Koskinen}, \binits{S.V.}},
\bauthor{\bsnm{Martikainen}, \binits{P.T.}},
\bauthor{\bsnm{H{\"a}rk{\"a}nen}, \binits{T.T.}},
\bauthor{\bsnm{Luoto}, \binits{R.M.}},
\bauthor{\bsnm{Aromaa}, \binits{A.J.}}:
\batitle{Official marital status, cohabiting, and self-rated health—time trends in finland, 1978--2001}.
\bjtitle{The European Journal of Public Health}
\bvolume{16}(\bissue{5}),
\bfpage{476}--\blpage{483}
(\byear{2006})
\end{barticle}
\endbibitem

\bibitem[\protect\citeauthoryear{Manzoli et~al.}{2007}]{manzoli2007marital}
\begin{barticle}
\bauthor{\bsnm{Manzoli}, \binits{L.}},
\bauthor{\bsnm{Villari}, \binits{P.}},
\bauthor{\bsnm{Pirone}, \binits{G.M.}},
\bauthor{\bsnm{Boccia}, \binits{A.}}:
\batitle{Marital status and mortality in the elderly: a systematic review and meta-analysis}.
\bjtitle{Social science \& medicine}
\bvolume{64}(\bissue{1}),
\bfpage{77}--\blpage{94}
(\byear{2007})
\end{barticle}
\endbibitem

\bibitem[\protect\citeauthoryear{Leung et~al.}{2022}]{leung2022association}
\begin{barticle}
\bauthor{\bsnm{Leung}, \binits{C.Y.}},
\bauthor{\bsnm{Huang}, \binits{H.-L.}},
\bauthor{\bsnm{Abe}, \binits{S.K.}},
\bauthor{\bsnm{Saito}, \binits{E.}},
\bauthor{\bsnm{Islam}, \binits{M.R.}},
\bauthor{\bsnm{Rahman}, \binits{M.S.}},
\bauthor{\bsnm{Ikeda}, \binits{A.}},
\bauthor{\bsnm{Sawada}, \binits{N.}},
\bauthor{\bsnm{Tamakoshi}, \binits{A.}},
\bauthor{\bsnm{Gao}, \binits{Y.-T.}}, \betal:
\batitle{Association of marital status with total and cause-specific mortality in asia}.
\bjtitle{JAMA network open}
\bvolume{5}(\bissue{5}),
\bfpage{2214181}--\blpage{2214181}
(\byear{2022})
\end{barticle}
\endbibitem

\bibitem[\protect\citeauthoryear{Herre et~al.}{2020}]{herre2020marriages}
\begin{botherref}
\oauthor{\bsnm{Herre}, \binits{B.}},
\oauthor{\bsnm{Samborska}, \binits{V.}},
\oauthor{\bsnm{Ortiz-Ospina}, \binits{E.}},
\oauthor{\bsnm{Roser}, \binits{M.}}:
Marriages and divorces.
Our World in Data
(2020)
\end{botherref}
\endbibitem

\bibitem[\protect\citeauthoryear{Cantalini et~al.}{2024}]{cantalini2024cohabitation}
\begin{barticle}
\bauthor{\bsnm{Cantalini}, \binits{S.}},
\bauthor{\bsnm{Ohlsson-Wijk}, \binits{S.}},
\bauthor{\bsnm{Andersson}, \binits{G.}}:
\batitle{Cohabitation and marriage formation in times of fertility decline: The case of {S}weden in the twenty-first century}.
\bjtitle{European Journal of Population}
\bvolume{40}(\bissue{1}),
\bfpage{15}
(\byear{2024})
\end{barticle}
\endbibitem

\bibitem[\protect\citeauthoryear{M{\"a}enp{\"a}{\"a}}{2009}]{maenpaa2009cohabiting}
\begin{botherref}
\oauthor{\bsnm{M{\"a}enp{\"a}{\"a}}, \binits{E.}}:
Cohabiting partners socioeconomic characteristics and the transition to marriage in {F}inland.
Finnish yearbook of population research,
63--78
(2009)
\end{botherref}
\endbibitem

\bibitem[\protect\citeauthoryear{Zahl-Olsen et~al.}{2023}]{zahl2023cohabitation}
\begin{barticle}
\bauthor{\bsnm{Zahl-Olsen}, \binits{R.}},
\bauthor{\bsnm{Thuen}, \binits{F.}},
\bauthor{\bsnm{Stea}, \binits{T.H.}}:
\batitle{Cohabitation, marriage, and union dissolution in norway: A comparative prospective study}.
\bjtitle{Journal of Divorce \& Remarriage}
\bvolume{64}(\bissue{5-6}),
\bfpage{199}--\blpage{216}
(\byear{2023})
\end{barticle}
\endbibitem

\bibitem[\protect\citeauthoryear{Jalovaara}{2013}]{jalovaara2013socioeconomic}
\begin{barticle}
\bauthor{\bsnm{Jalovaara}, \binits{M.}}:
\batitle{Socioeconomic resources and the dissolution of cohabitations and marriages}.
\bjtitle{European Journal of Population/Revue Europ{\'e}enne de D{\'e}mographie}
\bvolume{29}(\bissue{2}),
\bfpage{167}--\blpage{193}
(\byear{2013})
\end{barticle}
\endbibitem

\bibitem[\protect\citeauthoryear{Liefbroer and Dourleijn}{2006}]{liefbroer2006unmarried}
\begin{barticle}
\bauthor{\bsnm{Liefbroer}, \binits{A.C.}},
\bauthor{\bsnm{Dourleijn}, \binits{E.}}:
\batitle{Unmarried cohabitation and union stability: Testing the role of diffusion using data from 16 european countries}.
\bjtitle{Demography}
\bvolume{43}(\bissue{2}),
\bfpage{203}--\blpage{221}
(\byear{2006})
\end{barticle}
\endbibitem

\bibitem[\protect\citeauthoryear{Schwanitz et~al.}{2026}]{schwanitz2026changing}
\begin{botherref}
\oauthor{\bsnm{Schwanitz}, \binits{K.}},
\oauthor{\bsnm{Palumbo}, \binits{L.}},
\oauthor{\bsnm{Berrington}, \binits{A.}},
\oauthor{\bsnm{Jalovaara}, \binits{M.}}:
The changing educational gradient in nontraditional attitudes toward family behavior: A cross-national study.
Population and Development Review
(2026)
\end{botherref}
\endbibitem

\bibitem[\protect\citeauthoryear{Rahnu and Jalovaara}{2023}]{rahnu2023partnership}
\begin{barticle}
\bauthor{\bsnm{Rahnu}, \binits{L.}},
\bauthor{\bsnm{Jalovaara}, \binits{M.}}:
\batitle{Partnership dynamics and entry into parenthood: Comparison of finnish birth cohorts 1969--2000}.
\bjtitle{Advances in Life Course Research}
\bvolume{56},
\bfpage{100548}
(\byear{2023})
\end{barticle}
\endbibitem

\bibitem[\protect\citeauthoryear{Kalmijn}{1998}]{kalmijn1998intermarriage}
\begin{barticle}
\bauthor{\bsnm{Kalmijn}, \binits{M.}}:
\batitle{Intermarriage and homogamy: Causes, patterns, trends}.
\bjtitle{Annual review of sociology}
\bvolume{24}(\bissue{1}),
\bfpage{395}--\blpage{421}
(\byear{1998})
\end{barticle}
\endbibitem

\bibitem[\protect\citeauthoryear{McPherson et~al.}{2001}]{mcpherson2001birds}
\begin{barticle}
\bauthor{\bsnm{McPherson}, \binits{M.}},
\bauthor{\bsnm{Smith-Lovin}, \binits{L.}},
\bauthor{\bsnm{Cook}, \binits{J.M.}}:
\batitle{Birds of a feather: Homophily in social networks}.
\bjtitle{Annual review of sociology}
\bvolume{27}(\bissue{1}),
\bfpage{415}--\blpage{444}
(\byear{2001})
\end{barticle}
\endbibitem

\bibitem[\protect\citeauthoryear{Jalovaara}{2001}]{jalovaara2001socio}
\begin{barticle}
\bauthor{\bsnm{Jalovaara}, \binits{M.}}:
\batitle{Socio-economic status and divorce in first marriages in {F}inland 1991-93}.
\bjtitle{Population Studies}
\bvolume{55}(\bissue{2}),
\bfpage{119}--\blpage{133}
(\byear{2001})
\end{barticle}
\endbibitem

\bibitem[\protect\citeauthoryear{Yodanis}{2005}]{yodanis2005divorce}
\begin{barticle}
\bauthor{\bsnm{Yodanis}, \binits{C.}}:
\batitle{Divorce culture and marital gender equality: A cross-national study}.
\bjtitle{Gender \& society}
\bvolume{19}(\bissue{5}),
\bfpage{644}--\blpage{659}
(\byear{2005})
\end{barticle}
\endbibitem

\bibitem[\protect\citeauthoryear{Bhattacharya et~al.}{2024}]{bhattacharya2024urban}
\begin{barticle}
\bauthor{\bsnm{Bhattacharya}, \binits{K.}},
\bauthor{\bsnm{Roy}, \binits{C.}},
\bauthor{\bsnm{Takko}, \binits{T.}},
\bauthor{\bsnm{Rotkirch}, \binits{A.}},
\bauthor{\bsnm{Kaski}, \binits{K.}}:
\batitle{Urban residential clustering and mobility of ethnic groups: impact of fertility}.
\bjtitle{npj Complexity}
\bvolume{1}(\bissue{1}),
\bfpage{16}
(\byear{2024})
\end{barticle}
\endbibitem

\bibitem[\protect\citeauthoryear{Cox}{1972}]{cox1972regression}
\begin{barticle}
\bauthor{\bsnm{Cox}, \binits{D.R.}}:
\batitle{Regression models and life-tables}.
\bjtitle{Journal of the royal statistical society: Series B (methodological)}
\bvolume{34}(\bissue{2}),
\bfpage{187}--\blpage{202}
(\byear{1972})
\end{barticle}
\endbibitem

\bibitem[\protect\citeauthoryear{Saarela et~al.}{2023}]{saarela2023divorce}
\begin{barticle}
\bauthor{\bsnm{Saarela}, \binits{J.}},
\bauthor{\bsnm{Kolk}, \binits{M.}},
\bauthor{\bsnm{Uggla}, \binits{C.}}:
\batitle{Divorce among exogamous couples: The role of language convergence}.
\bjtitle{Acta Sociologica}
\bvolume{66}(\bissue{4}),
\bfpage{402}--\blpage{420}
(\byear{2023})
\end{barticle}
\endbibitem

\bibitem[\protect\citeauthoryear{Jalovaara}{2003}]{jalovaara2003joint}
\begin{barticle}
\bauthor{\bsnm{Jalovaara}, \binits{M.}}:
\batitle{The joint effects of marriage partners' socioeconomic positions on the risk of divorce}.
\bjtitle{Demography}
\bvolume{40}(\bissue{1}),
\bfpage{67}--\blpage{81}
(\byear{2003})
\end{barticle}
\endbibitem

\bibitem[\protect\citeauthoryear{Mansfeld}{2023}]{mansfeld2023international}
\begin{barticle}
\bauthor{\bsnm{Mansfeld}, \binits{L.}}:
\batitle{International migration and its short-term effect on partnership stability}.
\bjtitle{Population, Space and Place}
\bvolume{29}(\bissue{4}),
\bfpage{38}
(\byear{2023})
\end{barticle}
\endbibitem

\end{thebibliography}

\end{document}